\documentclass[reprint, aps,prd,twocolumn,showpacs,showkeys, 10pt, longbibliography, nolinenumbers, floatfix]{revtex4-2}
\usepackage{tikz}
\usetikzlibrary{positioning,arrows.meta}
\usepackage{amsmath}
\usepackage{graphicx}
\usepackage{float}
\usepackage{dcolumn}
\usepackage{multirow}
\usepackage{natbib}
\usepackage{changes}
\usepackage[hidelinks]{hyperref}
\usepackage{enumerate}
\usepackage{verbatim}
\usepackage{orcidlink}
\usepackage{titlesec}
\usepackage{subcaption}
\usepackage{caption}
\usepackage{array}

\titlespacing*{\section}{0pt}{\baselineskip}{0pt}
\titlespacing*{\subsection}{0pt}{\baselineskip}{0pt}

\begin{document}

\title{ Mapping Compact Stars Through Dimensionality Reduction and Clustering}

\author{D. Neraki}

%\author{G. Koufetidis}

%\author{I. Stergakis}
%\email{istergak@auth.gr}
%\author{Veronica Dexheimer$^2$}

\author{Th. Diakonidis}
%\email{thdiakonidis@auth.gr}
%\author{Veronica Dexheimer$^2$}

\author{Ch.C. Moustakidis}
%\email{moustaki@auth.gr}

%\author{C.C.C}
%\email{moustaki@auth.gr}

\affiliation{Department of Theoretical Physics, Aristotle University of Thessaloniki, 54124 Thessaloniki, Greece }

%%%%%%%%%%%%%%%%%%%%%%%%%%%%%%%%%%%%%%%%%%%%%%%%%%%%%%%%%%%%%%%%%%%%%%%%%%%%%%%%
\begin{abstract}
In previous work, we demonstrated that supervised machine-learning methods can distinguish hadronic and quark-star configurations with high accuracy. Here, we investigate whether this distinction can also be recovered through clustering by exploiting the geometric structure of compact-star parameter space. We analyze 37528 stellar configurations generated from 3991 equations of state (EoSs), described by five features: mass, radius, the logarithm of the tidal deformability, the tidal Love number, and central pressure. We compare clustering in the original feature space with clustering after dimensionality reduction using principal component analysis (PCA), Isomap, UMAP, and PaCMAP. A systematic grid search optimizes the dimensionality-reduction and clustering hyperparameters using the adjusted Rand index (ARI) as the optimization criterion. Nonlinear dimensionality reduction substantially improves agreement between the resulting clusters and the known physical categories. For the full dataset, UMAP combined with Gaussian mixture modeling achieves the best performance, with an ARI of approximately 0.948 and a clustering accuracy of 98.69\%. We further examine the astrophysically relevant mass interval $1.2 \leq M/M_\odot \leq 2.0$, where hadronic and quark-star configurations exhibit greater overlap. In this restricted range, PaCMAP achieves an ARI of approximately 0.902, demonstrating that the relative performance of the methods depends on the stellar-mass range. Our results highlight the importance of nonlinear dimensionality reduction for separating hadronic and quark-star configurations.
\end{abstract}

%\pacs{26.60.-c, 26.60.Kp, 97.60.Jd}


\maketitle

%%%%%%%%%%%%%%%%%%%%%%%%%%%%%%%%%%%%%%%%%%%%%%%%%%%%%%%%%%%%%%%%%%%%%%%%%%%%%%%%
%\end{abstract}
%%%%%%%%%%%%%%%%%%%%%%%%%%

\section{Introduction}
%%%%%%%%%%%%%%%%%%%%%%%%%%%%%
The study of compact astrophysical objects is a major area of modern research~\cite{Shapiro:1983du,Haensel2007NeutronS1,Glendenning-2000,schaffner-bielich_2020}. Combining astrophysical observations with theoretical models provides valuable insights into nuclear matter under extreme conditions. Since terrestrial experiments cannot fully probe dense nuclear matter, gravitational-wave observations from compact-object mergers offer an important complementary source of information, alongside observations of isolated neutron stars and compact objects in binary systems. The main types of theoretically predicted compact stars are neutron stars, quark stars, and hybrid stars, which combine features of the first two. Neutron-star matter may contain not only neutrons and protons but also other particles, such as hyperons, pions, and kaons. Thus, their EoS strongly depends on the assumed composition. Quark stars, on the other hand, are assumed to consist of deconfined up, down, and strange quark matter, with different models describing their interactions in different ways. Despite their different compositions, these stars can have very similar mass–radius relations, especially above one solar mass. Therefore, mass and radius measurements alone may not be sufficient to distinguish between them.

Beyond the traditional approaches based on theory and observations, statistical methods provide a useful way to combine both. In recent years, Bayesian inference and machine learning (ML) techniques have been widely applied to the study of neutron stars and dense matter~\cite{Read-2009,raithel2016neutron,Ozel-2009,Jiang-2023,Zhou-2023,Huth-2022,Peter-2024,Patra-2025,Imam-2024,Patra-2022,Imam-2022,Clement-2025,Fujimoto-2018,Fujimoto-2020,Thakur-2024,Krastev-2023,Guo-2024,Chatterjee-2024,Zhou-2023b,Soma-2024,Li-2025,Bejger-2025,Papigkiotis-2025,Ventagli-2025,Fujimoto-2024,Carvalho-2024a,Carvalho-2024b,Brandes-2024,Fujimoto-2021,Ferreira-2021,Thakur-2025,Han-2021,Han-2023,Ventagli-2024,Stergakis-2026}.
However, only a few studies have focused on the classification of compact objects. These include the classification of low-mass X-ray binaries according to the nature of their compact objects~\cite{Pattnaik-2021}, comparisons of ML methods for X-ray binary classification~\cite{de Beurs-2022}, and the identification of hyperons in neutron stars~\cite{Carvalho-2024b}.
To the best of our knowledge, no previous study has specifically addressed the distinction between neutron stars and quark stars.

Building on our previous study ~\cite{Neraki-2026}, the present work
explores an alternative approach based on dimensionality reduction
and clustering. Specifically, we investigate whether the geometric
structure of the parameter space can reveal a meaningful separation
between neutron stars and quark stars by combining 
dimensionality-reduction techniques with clustering algorithms.

The relevant stellar observables are not necessarily distributed in a manner that allows physically distinct populations to be separated by conventional clustering algorithms. The nonlinear dependence of stellar structure on the equation of state (EoS), together with correlations among macroscopic observables, may produce a complex geometric organization of the data. Consequently, clustering directly in the original feature space may fail to recover meaningful groupings. Dimensionality reduction offers a complementary approach by constructing lower-dimensional representations in which relevant geometric relationships may become more accessible to subsequent clustering.

In this work, we investigate both linear and nonlinear dimensionality-reduction techniques, combined with clustering algorithms characterized by different assumptions about the underlying data structure. By comparing these approaches, we examine whether the geometric organization of the stellar observables can reveal a separation between hadronic and quark-star configurations that is not readily apparent in the original feature space. We also investigate how the resulting separation depends on the stellar-mass interval, with particular emphasis on the astrophysically relevant range of $(1.2 \leq M/M_{\odot} \leq 2.0$).

The paper is organized as follows. Section II presents the theoretical framework, describing the different classes of equations of state employed in the present study. Section III discusses the data preparation, while Section IV describes the data analysis methodology. The main results are presented and discussed in Section V, followed by a summary of the principal findings and conclusions in Section VI. Finally, the Appendix provides tables summarizing the main results.
%%%%%%%%%%%%%%%%%%%%%%
%%%%%%%%%%%%
\section{The theoretical framework}
%\label{PolyLin_EOSs}
%%%%%%%%%%%%%%%%%%%%%%%%%%%%%%
In this section, we outline the basic assumptions and nuclear physics used to construct the equations of state (EOSs) for neutron and quark stars. We then briefly introduce the Tolman–Oppenheimer–Volkoff (TOV) equations, which describe the structure of compact stars, and present the theoretical framework for calculating their tidal deformability.

%%%%%%%%%%%%%%%%%%%%%%%%%%%%%%%%%%%%
\subsection{Equations of state of neutron stars}
In the present analysis, beyond incorporating a diverse set of equations of state, it is essential to ensure extensive coverage of the mass-radius parameter space. Such coverage enables the construction of a sufficiently large dataset and enhances the generalizability of the models to be developed.  In this study, we assume the polytropic region extends over the interval [$\rho_0$, $7.5 \rho_0$], where $\rho_0=0.16 \ {\rm fm}^{-3}$ is the nuclear saturation density, which will also be denoted as $\rho_{\rm sat}$. We divide the region into four segments, with equal lengths in the logarithm of mass density $\rho$. For each segment, we allow four possible choices of $\Gamma_i$, namely $\{1,2,3,4\}$. We also employ HLPS-2 and HLPS-3, as the "main" EoSs before the transition to polytropic behavior~\cite{Hebeler-2013}.
To this end, a systematic strategy is adopted involving the artificial generation of a large ensemble of distinct equations of state. Within this framework, polytropic equations of state are employed as a practical and efficient means of generating the required dataset. In particular, we adopt the method introduced in Ref.~\cite{Read-2009} and subsequently applied in Refs.~\cite{raithel2016neutron,Ozel-2009}. Since this method has recently been employed for the classification of compact objects (see Ref.~\cite{Neraki-2026}), we refer the reader to that work for all computational details.

%%%%%%%%%%%%%%%%%%%%%%%%%%%%%%%%
\subsection{Equations of state of quark stars} 
%%%%%%%%%%%%%%%%%%%%%%%%%%%%%%
For the study of quark stars and the construction of the corresponding equations of state, we employ two theoretical frameworks: (a) the MIT bag model and (b) the  Color-Flavor Locked  (CFL) model. In particular, the MIT bag model is one of the simplest phenomenological frameworks for describing quark-star matter~\cite{Haensel2007NeutronS1,schaffner-bielich_2020}. This  model  treats quark matter as a gas of free, relativistic quarks confined within a finite region (“bag”), which is stabilized by a vacuum pressure $B$. This parameter, assumed to be constant, is commonly referred to as the MIT bag constant~\cite{schaffner-bielich_2020}. Within this framework, the resulting EoS  takes the form of a linear relation between pressure and energy density, and can be expressed as $P=\left(\epsilon-4B\right)/3$.
%%%%%
Despite its simplicity, stemming from the fact that the EoS  is governed by a single parameter into which all interaction effects are effectively absorbed, the model provides an adequate description of the fundamental properties of quark stars, provided an appropriate choice of the parameter $B$ is made. The CFL  model is based on the hypothesis that  quark matter composed of u, d, and s quarks, commonly referred to as strange matter, may exhibit an energy per baryon lower than that of both nuclear matter and two-flavor (u–d) quark matter~\cite{Witten-1984,Bodmer-1971}.  
In conjunction with theoretical expectations for the appearance of deconfined quark matter at supranuclear densities~\cite{Ivanenko-1965,Itoh-1970,Collins-1975,Weber-2005,schaffner-bielich_2020}, this conjecture has stimulated extensive investigations into the possible existence of exotic compact objects known as strange stars~\cite{schaffner-bielich_2020,Glendenning-2000,Alock-1986,Hanesel-1986}. Owing to their distinctive composition, such objects are predicted to sustain configurations with arbitrarily small masses and radii~\cite{schaffner-bielich_2020}.
At asymptotically high densities quark masses become negligible relative to the chemical potential. Under such conditions, quark matter is expected to enter a superfluid phase in which quarks of all flavors and colors form Cooper pairs with a common Fermi momentum. This phase is known as the CFL phase~\cite{Alford-2001a,Alford-2008,Rajagopal-2000,Alford-1999,oikonomou2023color,flores2017constraining}.
Self-bound compact stars composed entirely of quark matter, referred to as strange stars, may arise over a broad range of parameters within the MIT bag model EoS~\cite{lugones2002color}. Studies of their structure further indicate that color superconductivity can significantly modify their mass–radius relation, allowing for substantially larger maximum masses~\cite{lugones2003high,horvath2004self}. The detailed formalism of the CFL model and the derivation of the corresponding equations of state have already been presented in Ref.~\cite{Neraki-2026}, together with the relevant references cited therein.

%%%%%%%%%%%%%%%%%%%%%%%
\subsection{TOV equations and Tidal Deformability }
%%%%%%%%%%%%%%%%%%%%%%%%%%%%%%%%%%%%%%%%%%%%%%
The mechanical equilibrium of stellar matter is governed by a coupled system of two differential equations: the well-known TOV equations, together with the EoS  of the fluid, ${\cal \epsilon} = {\cal \epsilon}(P)$. This system can be expressed as follows~\cite{Shapiro:1983du,Haensel2007NeutronS1,Glendenning-2000,schaffner-bielich_2020}
\begin{eqnarray}
\frac{dP(r)}{dr}&=&-\frac{G{\cal \epsilon}(r) M(r)}{c^2r^2}\left(1+\frac{P(r)}{{\cal \epsilon}(r)}\right) \nonumber \\
&\times&
 \left(1+\frac{4\pi P(r) r^3}{M(r)c^2}\right) \left(1-\frac{2GM(r)}{c^2r}\right)^{-1},
\label{TOV-1}
\end{eqnarray}
%%%%
\begin{equation}
\frac{dM(r)}{dr}=\frac{4\pi r^2}{c^2}{\cal \epsilon}(r).
\label{TOV-2}
\end{equation}
%%%%%%%%%%%%%%%
The solution of the coupled differential equations (\ref{TOV-1}) and (\ref{TOV-2}) for $P(r)$ and $M(r)$ necessitates their numerical integration from the stellar center ($r = 0$) outward to the radius $r = R$, where the pressure effectively vanishes. At this point, the corresponding values of the stellar radius and gravitational mass are determined.

Gravitational waves from inspiraling binary neutron star (NS) systems are among the main sources for terrestrial detectors~\cite{Postnikov-2010,Baiotti-2019,Flanagan-08,Hinderer-08,Damour-09,Hinderer-10,Koliogiannis-2021}. Besides measuring the component masses, tidal effects can also be probed during the final orbits before merger~\cite{Flanagan-08}.
The NS response to an external tidal field is described by the dimensionless tidal Love number $k_2$, which depends on the stellar mass and the EoS. It relates the induced quadrupole moment $Q_{ij}$ to the applied tidal field $E_{ij}$ according to~\cite{Flanagan-08}
\begin{equation}
Q_{ij}=-\frac{2}{3}k_2\frac{R^5}{G}E_{ij}\equiv- \lambda E_{ij},
\label{Love-1}
\end{equation}
where $\lambda=2R^5k_2/3G$ is a key quantity, which is called tidal deformability. The tidal Love number $k_2$  is a highly informative quantity, as it depends not only on the stellar mass and radius but also on the internal density distribution. Therefore, it connects the macroscopic properties of compact stars with the microscopic properties of dense nuclear matter and is given by~\cite{Flanagan-08,Hinderer-08} 
\begin{eqnarray}
k_2&=&\frac{8C^5}{5}\left(1-2C\right)^2\left[2-y_R+(y_R-1)2C \right]
\nonumber \\
&\times&
\left[\frac{}{} 2C \left(6  -3y_R+3C (5y_R-8)\right) \right. \nonumber \\
&+& 4C^3 \left.  \left(13-11y_R+C(3y_R-2)+2C^2(1+y_R)\right)\frac{}{} \right.\nonumber \\
&+& \left. 3\left(1-2C \right)^2\left[2-y_R+2C(y_R-1)\right] {\rm ln}\left(1-2C\right)\right]^{-1},
\label{k2-def}
\end{eqnarray}
where $C$ is the compactness parameter $C=GM/Rc^2$ while  
the quantity $y_R$ is determined by solving the following differential equation
\begin{equation}
r\frac{dy(r)}{dr}+y^2(r)+y(r)F(r)+r^2Q(r)=0, 
\label{D-y-1}
\end{equation}
with the initial condition $ y(0)=2$~\cite{Hinderer-10}.  $F(r)$ and $Q(r)$ are functionals of $\epsilon(r)$, $P(r)$ and $M(r)$. Further details on the calculation of the parameter $y_R$ are provided in Refs.~\cite{Postnikov-2010,Hinderer-10}.  Eq.~(\ref{D-y-1})  must be integrated self-consistently, together with the  TOV equations. The numerical solution of these equations provides the mass $M$, the radius $R$ of the NS, and the value of $y_R=y(R)$.  In addition, an important and well-measured quantity by the gravitational-wave detectors, which can be treated as a tool to impose constraints on the EoS, is the dimensionless tidal deformability $\Lambda$, defined as 
\begin{equation}
    \Lambda=\frac{2}{3}k_2 \left(\frac{c^2R}{GM}\right)^5
\label{dimens-tidal}    
\end{equation}
%%%
We note that $\Lambda$ is sensitive to the neutron star radius, hence can provide information for the low-density part of the EoS, which is also related to the structure and properties of finite nuclei.

%%%%%%%%%%%%%%%%%%%%%%%%%
\section{Dataset Preparation}
%%%%%%%%%%%%%%%%%%%%%%%%%%%%
 The dataset used consists of  mass, radius, tidal deformability, Love number ($k_2$) and central pressure as features. It comprises 37528 samples, with two classes: neutron stars and quark stars belonging to a total of 3991 EoSs, nearly half of them of hadronic type (2047) and the other half quark type (1944). For each EoS, we calculate different values for $M,R,k_2, \Lambda, P_c$ that span the entire M-R line.
%%%%%%%%%%%%%%%%%%%%%%%%%%%%%%%%%%%

\subsection{Feature Relationships}
To explore the relationships between the input features, we constructed a Pearson correlation matrix. This matrix quantifies the linear relationships between the features, providing insight into which features are most strongly correlated. We observed that the radius $R$ and the Love number ($k_2$) exhibited the strongest correlation with a moderate correlation coefficient of -0.64. In all other cases, the correlations were weaker.

\begin{figure}[H]
\centering
\includegraphics[width=0.4\textwidth]{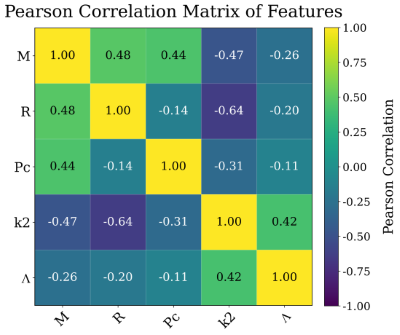}
\caption{Pearson correlation matrix showing the linear correlations between the selected features.}
\label{fig:correlation_matrix}
\end{figure}

The tidal deformability spans several orders of magnitude over the range of neutron-star masses considered in this work, leading to a highly skewed distribution that can dominate distance-based learning algorithms. To mitigate this effect, we use the natural logarithm of the tidal deformability, $\ln\Lambda$, instead of $\Lambda$. This transformation compresses the dynamic range, reduces the influence of extreme values, and produces a more balanced feature distribution while preserving the ordering of the data. Moreover, the logarithmic representation is physically well motivated, as many scaling relations involving the tidal deformability are naturally expressed in logarithmic form. The use of $\ln\Lambda$ therefore improves numerical stability and allows the clustering algorithms to exploit the information carried by the tidal deformability more effectively.

%%%%%%%%%%%%%%%%%%%%%%%%%%%%%%%%%%%%%%%%%%%%%%%%%%%%%%%%%%%%%%%%%%%%%%%%%%%%%%
\subsection{Clustering the data }
%%%%%%%%%%%%%%%%%%%%%%%%%%%%%%%%%%%%%%%%%%%%%%%%%%%%%%%%%%%%%%%%%%%%%%%%%%%%%%

In this work, clustering was performed both in the original five-dimensional feature space,
$(M,R,\ln\Lambda,k_2,P_c)$, and in the corresponding lower-dimensional embeddings generated by PCA,  Isomap, UMAP and PaCMAP. Prior to clustering, all features were standardized using the StandardScaler transformation. 

In the original five dimensional-feature space we used K-means,
Agglomerative Clustering, Gaussian Mixture Models (GMM), DBSCAN, and
HDBSCAN. K-means partitions the data into a predefined number of clusters
by minimizing the within-cluster variance \cite{MacQueen-1967}.
Agglomerative Clustering successively merges nearby groups to construct a
hierarchical representation of the data \cite{Murtagh-2012}. GMM models
the data as a probabilistic mixture of Gaussian distributions and allows
soft cluster assignments \cite{McLachlan-2000}. DBSCAN identifies clusters
as dense regions of feature space and naturally labels sparse points as
outliers \cite{Ester-1996}, whereas HDBSCAN extends this approach by
constructing a hierarchy of density-based clusters and is more suitable
for data with varying local densities \cite{Campello-2013}.

The clustering results are evaluated against the known physical
categories using the Adjusted Rand Index (ARI) \cite{Hubert-1985}. ARI compares the partition recovered by an unsupervised algorithm with the known physical
categories, while remaining invariant under an interchange of
cluster labels and correcting for agreement expected by chance. An ARI
equal to $1$ indicates identical partitions, values close to $0$ indicate
chance-level agreement, and negative values correspond to agreement below
chance.

For completeness, we also report a label-matched clustering accuracy.
Because cluster identifiers are arbitrary, the predicted clusters are
matched to the physical classes by maximizing the diagonal sum of the
confusion matrix. This optimal one-to-one assignment is obtained with the
Hungarian algorithm \cite{Kuhn-1955}. The Hungarian algorithm is used only
after clustering to report an interpretable accuracy; it does not affect
the dimensionality reduction, clustering, or ARI calculation.

To investigate the intrinsic structure of the Equation of State (EoS) parameter space, we combined dimensionality reduction techniques with unsupervised clustering algorithms. Dimensionality reduction projects the original high-dimensional data into a lower-dimensional latent space while preserving as much of the underlying structure as possible. The resulting embeddings facilitate both visualization and the identification of natural groups within the dataset. Clustering algorithms were subsequently applied to identify groups of EoSs.
We consider both linear and nonlinear dimensionality-reduction methods. Principal Component Analysis (PCA)  projects the data onto orthogonal
directions of maximum variance and provides a linear reference
representation \cite{Jolliffe-2002}.

The main focus of this work is on three complementary nonlinear
manifold-learning methods: Isomap, UMAP, and PaCMAP. Isomap constructs a
neighborhood graph among nearby stellar configurations and approximates
their separation through graph-based geodesic distances, rather than
through direct Euclidean distances in the original feature space
\cite{Tenenbaum-2000}. It is therefore useful for testing whether the
global curved geometry of the observable manifold contains information
that separates the two compact-star supercategories.

UMAP constructs a weighted neighborhood representation of the data and
optimizes a low-dimensional embedding that emphasizes the preservation of
local connectivity while retaining aspects of the large-scale organization
of the data \cite{McInnes-2018}. In the present context, UMAP provides a low-dimensional representation in which we examine whether stellar configurations belonging to the same class occupy compact, mutually distinct regions that a clustering algorithm can recover.

PaCMAP provides an independent nonlinear projection by jointly
considering pairs of nearby, intermediate, and distant points
\cite{Wang-2021}. This construction aims to balance the preservation of
local neighborhoods with the broader arrangement of the data. PaCMAP provides a further nonlinear projection, based on a different weighting of local and global pair interactions, which allows us to examine whether the separation observed with Isomap and UMAP is also visible in a third embedding.

\begin{figure}[t]
\centering

\begin{tikzpicture}[
node distance=8mm,
box/.style={
draw,
rounded corners=2pt,
minimum width=5.2cm,
minimum height=8mm,
align=center,
font=\small
},
arrow/.style={
-{Latex[length=2mm]},
thick
}
]

\node[box] (eos) {Hadronic and Quark-Star\\Equation-of-State Models};

\node[box,below=of eos] (tov) {Solve Tolman--Oppenheimer--Volkoff Equations};

\node[box,below=of tov] (obs)
{Compute Observable Quantities\\
$M,\;R,\;\ln\Lambda,\;k_2,\;P_c$};

\node[box,below=of obs] (scale)
{Feature Standardization\\
(StandardScaler)};

\node[box,below=of scale] (dr)
{Dimensionality Reduction\\
PCA $\bullet$ PaCMAP $\bullet$ Isomap $\bullet$ UMAP};

\node[box,below=of dr] (cluster)
{Unsupervised Clustering\\
K-means $\bullet$ Agglomerative Clustering\\ 
GMM$\bullet$ HDBSCAN $\bullet$ DBSCAN};

\node[box,below=of cluster] (ari)
{Performance Evaluation\\
Adjusted Rand Index (ARI)};

\draw[arrow] (eos) -- (tov);
\draw[arrow] (tov) -- (obs);
\draw[arrow] (obs) -- (scale);
\draw[arrow] (scale) -- (dr);
\draw[arrow] (dr) -- (cluster);
\draw[arrow] (cluster) -- (ari);

\end{tikzpicture}

\caption{Schematic overview of the dimensionality-reduction and clustering workflow. Hadronic and quark-star equations of state are used to generate stellar configurations by solving the Tolman--Oppenheimer--Volkoff and tidal-perturbation equations, yielding the corresponding feature vectors $(M,R,\ln\Lambda,k_2,P_c)$. After feature standardization, dimensionality reduction is performed using PCA, Isomap, UMAP, or PaCMAP. The resulting representations are analyzed using clustering algorithms, and agreement with the reference physical categories is quantified using the Adjusted Rand Index (ARI), which is also employed for hyperparameter selection.}
\label{fig:workflow}

\end{figure}
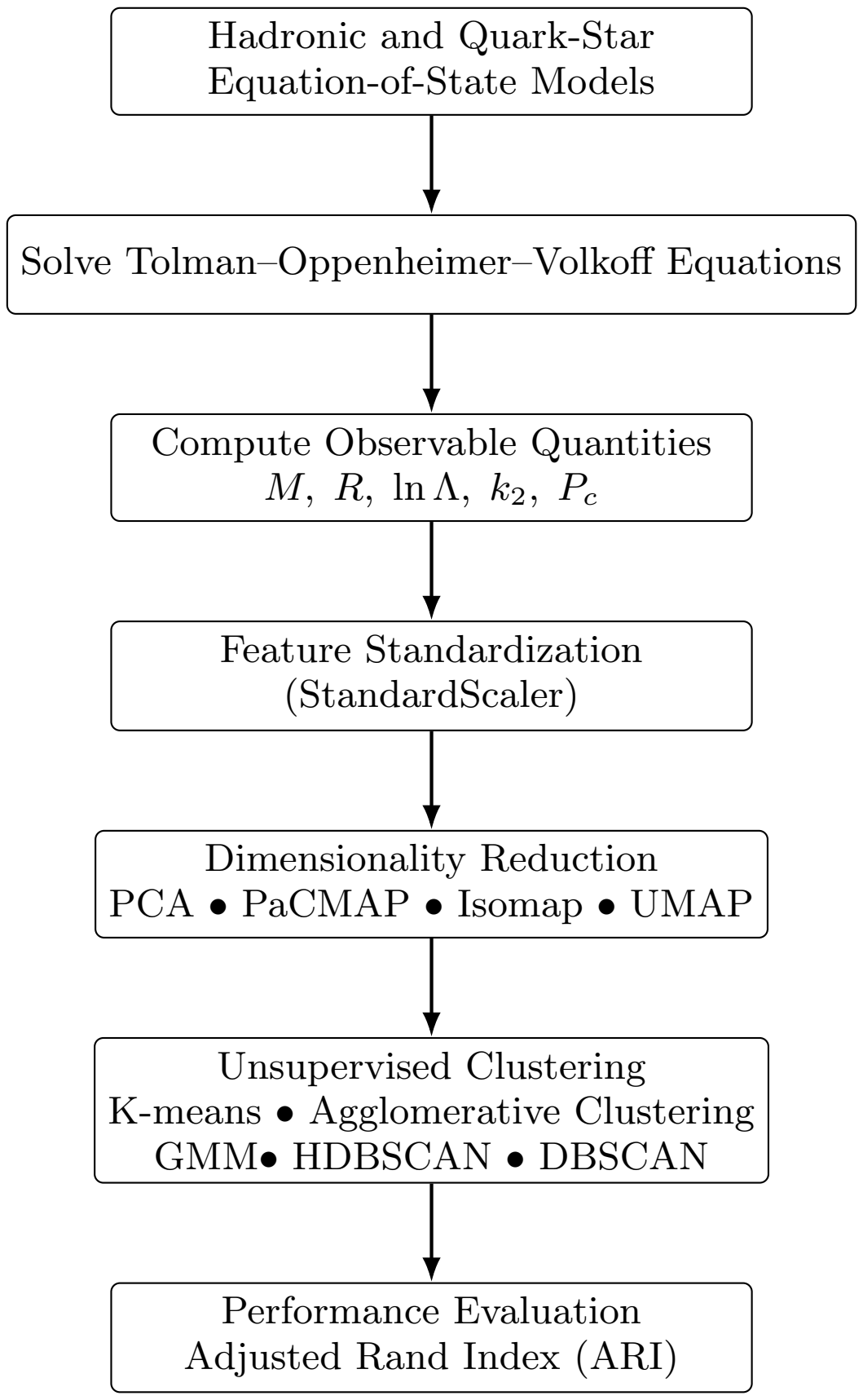

The overall workflow adopted in this study is summarized in Fig.~\ref{fig:workflow}. Starting from the generated hadronic and quark-star equations of state, the corresponding stellar observables are computed by solving the Tolman--Oppenheimer--Volkoff (TOV) equations. The resulting feature vectors are standardized, projected into lower-dimensional latent spaces, and clustered using K-means, Agglomerative Clustering, GMM, DBSCAN, and HDBSCAN. The clustering is then compared with the reference labels through the Adjusted Rand Index (ARI), which is also used to select the hyperparameters.

\begin{table}[t]
\caption{Geometric properties emphasized by the
dimensionality-reduction methods considered in this study.
PCA identifies directions of maximum variance,
Isomap approximates geodesic distances,
UMAP emphasizes local neighborhood and topological
structure, and PaCMAP balances local and global
relationships through controlled pairwise interactions.}

\label{tab:dr_methods}
\begin{ruledtabular}
\begin{tabular}{lc}
Method & Geometric property preserved \\
\hline
PCA & Linear variance \\
Isomap & Geodesic distances \\
UMAP & Local topology and global manifold structure \\
PaCMAP & Local neighborhoods and global structure through \\
& controlled pairwise relations \\
\end{tabular}
\end{ruledtabular}
\end{table}

\section{Dataset Analysis}

%%%%%%%%%%%%%%%%%%%%%%%%%%%%%%%%%%%%%%%%%%%%%%%%%%%%%%%%%%%%%%%%%%%%%%%%%%%%%%
\subsection{Clustering Results}
%%%%%%%%%%%%%%%%%%%%%%%%%%%%%%%%%%%%%%%%%%%%%%%%%%%%%%%%%%%%%%%%%%%%%%%%%%%%%%

To assess the ability of the different data representations to separate the EoS supercategories, clustering was first applied directly to the original five-dimensional feature space (Table~\ref{tab:5d_clustering}) and subsequently to the n-dimensional embeddings generated by PCA, Isomap, UMAP, PaCMAP. 

It should be noted that, for each clustering algorithm and each dimensionality-reduction method, hyperparameters were selected via a search that maximizes agreement (ARI) with the known physical labels (Appendix, Table~\ref{tab:clustering_performance_tot}). The results reported below therefore represent a best-case assessment of the separability achievable by each representation under optimal settings, rather than a demonstration that this separation emerges from a fully label-free pipeline with generic hyperparameters.

\begin{table}[t]
\caption{
Clustering performance obtained in the original
five-dimensional feature space
$(M,R,\ln\Lambda,k_2,P_c)$.
The reported values correspond to the highest
Adjusted Rand Index (ARI) obtained among the
evaluated configurations producing two clusters.
For K-means, 24 hyperparameter configurations
were evaluated, all yielding the same ARI
($-0.0007$).
The reported parameters represent one of the
tied configurations.
For DBSCAN and HDBSCAN, noise points were
included in the ARI calculation.
}
\label{tab:5d_clustering}
\begin{ruledtabular}
\begin{tabular}{lc}
\textbf{Clustering algorithm} &
\textbf{ARI} \\
\hline

Agglomerative Clustering &
\textbf{0.3596} \\

Gaussian Mixture Model (GMM) &
0.0808 \\

HDBSCAN &
0.0009 \\

DBSCAN &
0.0001 \\

K-means &
-0.0007 \\

\end{tabular}
\end{ruledtabular}
\end{table}

%%%%%%%%%%%%%%%%%%%%%%%%%%%%%%%%%%%%%%%%%%%%%%%%%%%%%%%%%%%%%%%%%%%%%%%%%%%%%%
\subsection{Effect of Embedding Dimensionality}
%%%%%%%%%%%%%%%%%%%%%%%%%%%%%%%%%%%%%%%%%%%%%%%%%%%%%%%%%%%%%%%%%%%%%%%%%%%%%%
To investigate the effect of the embedding dimensionality,
we calculated the clustering performance obtained using one-, two-, three-,
and four-dimensional representations for PCA, UMAP, Isomap, and PaCMAP.
(Appendix Table~\ref{tab:ari_dimensions} summarizes the corresponding
ARI values and reports the optimal embedding dimension for each method).
UMAP and PaCMAP achieve their best performance in three dimensions, whereas Isomap
shows a marginal preference for the four-dimensional representation followed by PCA with a preference in one dimension. The best clustering performance obtained for each representation is summarized in Table~\ref{tab:clustering_performance}.

\begin{table}[t]
\centering
\footnotesize

\caption{
Best clustering performance in the original
five-dimensional space and after dimensionality
reduction. UMAP and PaCMAP results are reported
as mean $\pm$ standard deviation over 10 seeds.
}

\label{tab:clustering_performance}

\begin{tabular}{llc}
\hline
Representation & Algorithm & ARI \\
\hline

Original 5D & Agglomerative & 0.3596 \\

\hline

PCA (1D) & Agglomerative & 0.3364 \\

\hline

Isomap (4D) & Agglomerative & 0.8137 \\

\hline

PaCMAP (3D) & GMM & $0.8213 \pm 0.0124$ \\

\hline

UMAP (3D) & GMM & $0.9484 \pm 0.0143$ \\

\hline
\end{tabular}

\end{table}

Among the clustering algorithms applied directly to the original feature space, Agglomerative Clustering achieved the highest agreement with the reference labels, yielding an Adjusted Rand Index of 0.359564. Applying PCA  prior to clustering resulted in a reduction of the ARI in all possible reduced dimensions, with the best overall result obtained by PCA (ARI = 0.3364) in one dimension. 

Nonlinear manifold learning techniques substantially enhanced the clustering quality. Isomap followed by Agglomerative clustering achieved an ARI of 0.814, PaCMAP with GMM (ARI 0.821), whereas UMAP with GMM yielded the highest clustering performance (ARI = 0.948), indicating that UMAP provides the most informative low-dimensional representation of the new parameter space for unsupervised discrimination of the two compact star categories.
(See Table~\ref{tab:clustering_performance_tot}
in the Appendix.)

For the UMAP and PaCMAP methods, each combination of hyperparameters was 
evaluated in 10 independent runs, using a different predefined random seed 
in each run. The use of multiple seeds is necessary due to the stochastic 
nature of the two algorithms, as different random initializations can lead 
to slightly different embeddings and, consequently, to different values 
of the evaluation metrics. For this reason, the performance of each 
configuration was not evaluated based on a single run, but rather on its 
behavior across all 10 runs.

For each configuration, the mean and standard deviation of the ARI and accuracy were calculated across the 10 runs. The mean represents the overall expected performance of the specific combination of hyperparameters, while the standard deviation provides a measure of the variability of the results across different seeds. Therefore, a small standard deviation indicates that the configuration exhibits stable and reproducible behavior regardless of random initialization, while a larger value indicates greater sensitivity to the choice of seed.
For this reason, the UMAP and PaCMAP results are presented as 
$\mathrm{mean} \pm \mathrm{standard\ deviation}$. In this way, the comparison 
of different configurations is not based solely on the best performance 
that may have occurred by chance in a single run, but takes into account 
both the average performance and the stability of the method.

%%%%%%%%%%%%%%%%%%%%%%%%%%%%%%%%%%%%%%%%%%%%%%%%%%%%%%%%%%%%%%%%%%%%%%%%%%%%%%
\subsection{Visualization of the Latent Space}
%%%%%%%%%%%%%%%%%%%%%%%%%%%%%%%%%%%%%%%%%%%%%%%%%%%%%%%%%%%%%%%%%%%%%%%%%%%%%%

The low-dimensional embeddings obtained using PCA, UMAP, Isomap, and PaCMAP are shown in Figs.~\ref{fig:pca2d}--\ref{fig:pacmap3d}. 
It should be emphasized that the embeddings shown in the following figures are not arbitrary realizations. For UMAP, Isomap, and PaCMAP, the embeddings correspond to the best-performing configurations obtained from the systematic hyperparameter search (summarized in Table~\ref{tab:grid_search} in Appendix). PCA is included as a linear reference method and is subjected to the same hyperparameter selection procedure, with its parameter space adapted to the characteristics of the linear projection. This allows its clustering performance to be assessed consistently alongside the nonlinear dimensionality reduction methods.

Starting from PCA, the first two principal components, which capture the largest linear variations in the data (after best one-dimension which can not be visualised) (see Fig. \ref{fig:pca2d}), do not provide a clear separation between the hadronic and quark-star supercategories. Instead, the dominant directions of variance reflect variations within the overall compact-star parameter space that are not directly associated with the physical distinction between the two compact star categories. As a result, the structure identified by clustering in the PCA representation shows only limited correspondence with the underlying physical classes, leading to a relatively low ARI. This behavior can be understood from the nonlinear relation between the EoS and the stellar observables: although the observables are strongly constrained by the underlying EoS through the TOV equations, their class-dependent structure is not necessarily aligned with the directions of maximum linear variance captured by PCA.

\begin{figure*}[t]
\centering

\begin{subfigure}[t]{0.49\textwidth}
    \centering
    \includegraphics[width=\linewidth]{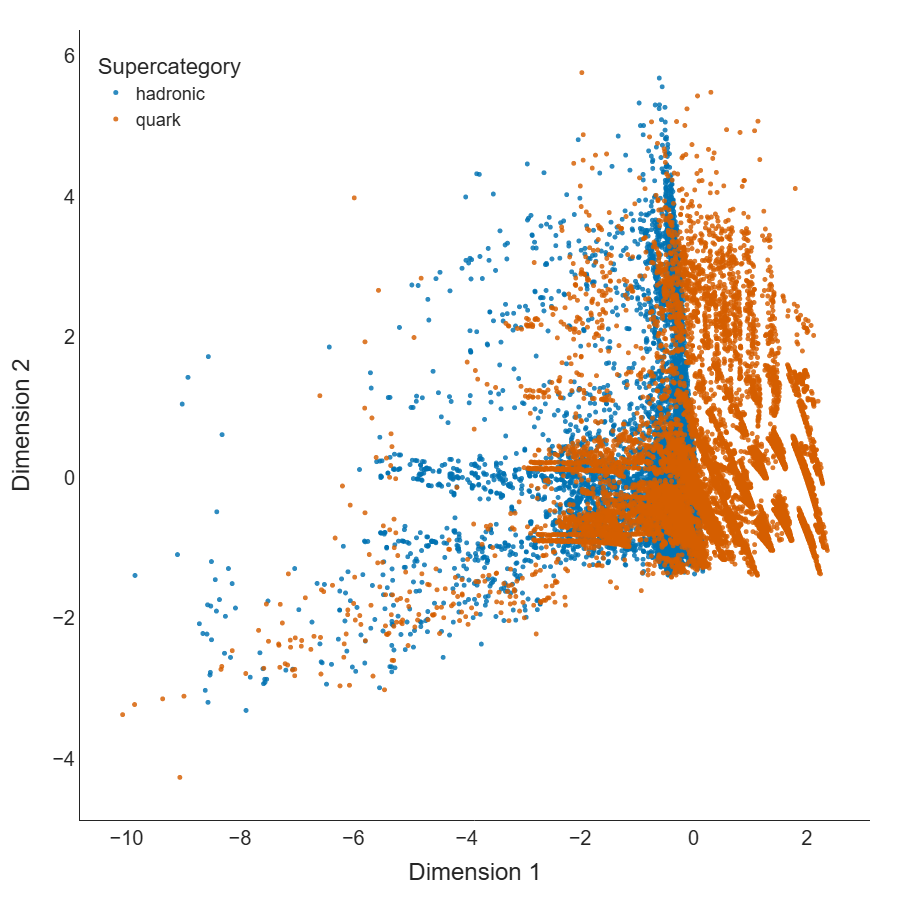}
    \caption{Ground-truth labels.}
\end{subfigure}
\hfill
\begin{subfigure}[t]{0.49\textwidth}
    \centering
    \includegraphics[width=\linewidth]{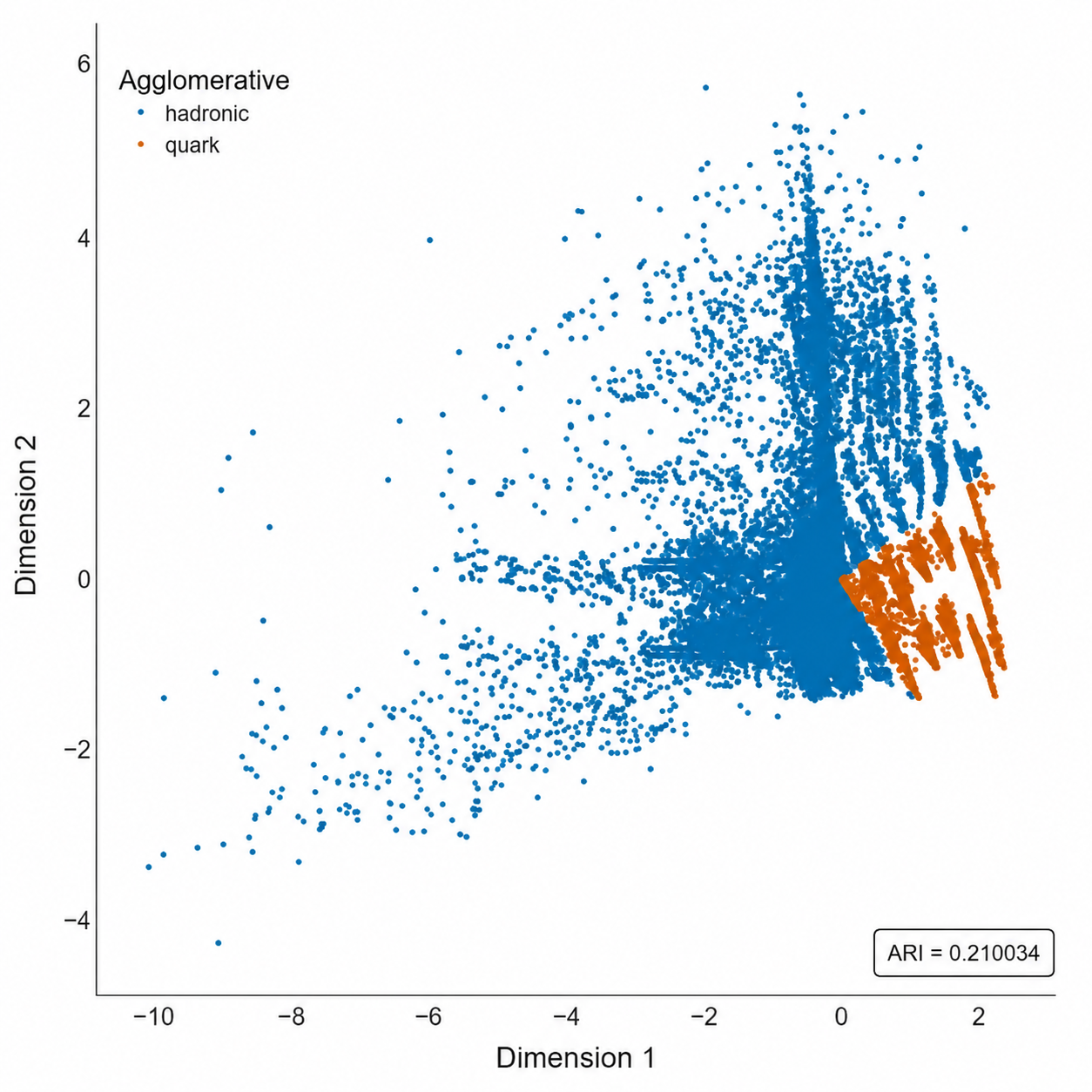}
    \caption{Agglomerative clustering in the PCA embedding.}
\end{subfigure}

\caption{Two-dimensional PCA projection of the original five-dimensional stellar-configuration space $(M,R,\ln\Lambda,k_2,P_c)$. (a) Reference physical labels distinguishing hadronic and quark-star configurations. (b) Clusters obtained using Agglomerative Clustering in the two-dimensional PCA space. The two-dimensional representation yields an ARI of 0.2100, indicating limited agreement with the reference categories. Although the highest PCA-based clustering performance is obtained in one dimension (ARI = 0.3364), the two-dimensional projection is presented to facilitate visualization.}
\label{fig:pca2d}
\end{figure*}

\begin{figure*}[t]
\centering

\begin{subfigure}[t]{0.46\textwidth}
    \centering
    \includegraphics[width=\linewidth]{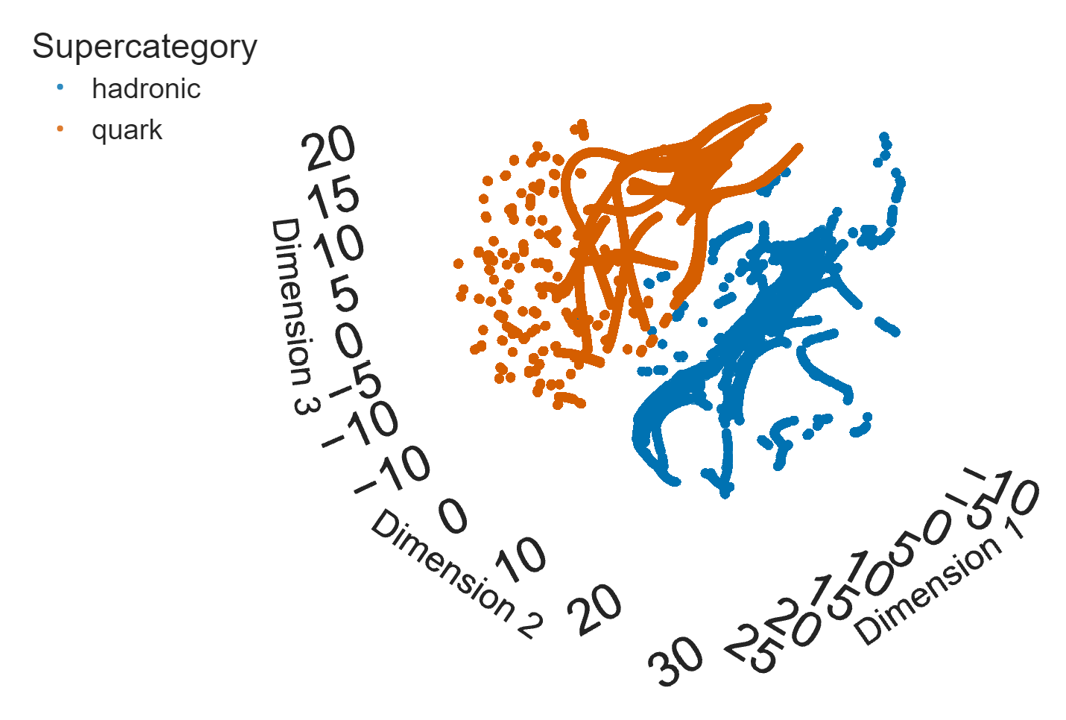}
    \caption{Ground-truth labels.}
\end{subfigure}
\hfill
\begin{subfigure}[t]{0.5\textwidth}
    \centering
    \includegraphics[width=\linewidth]{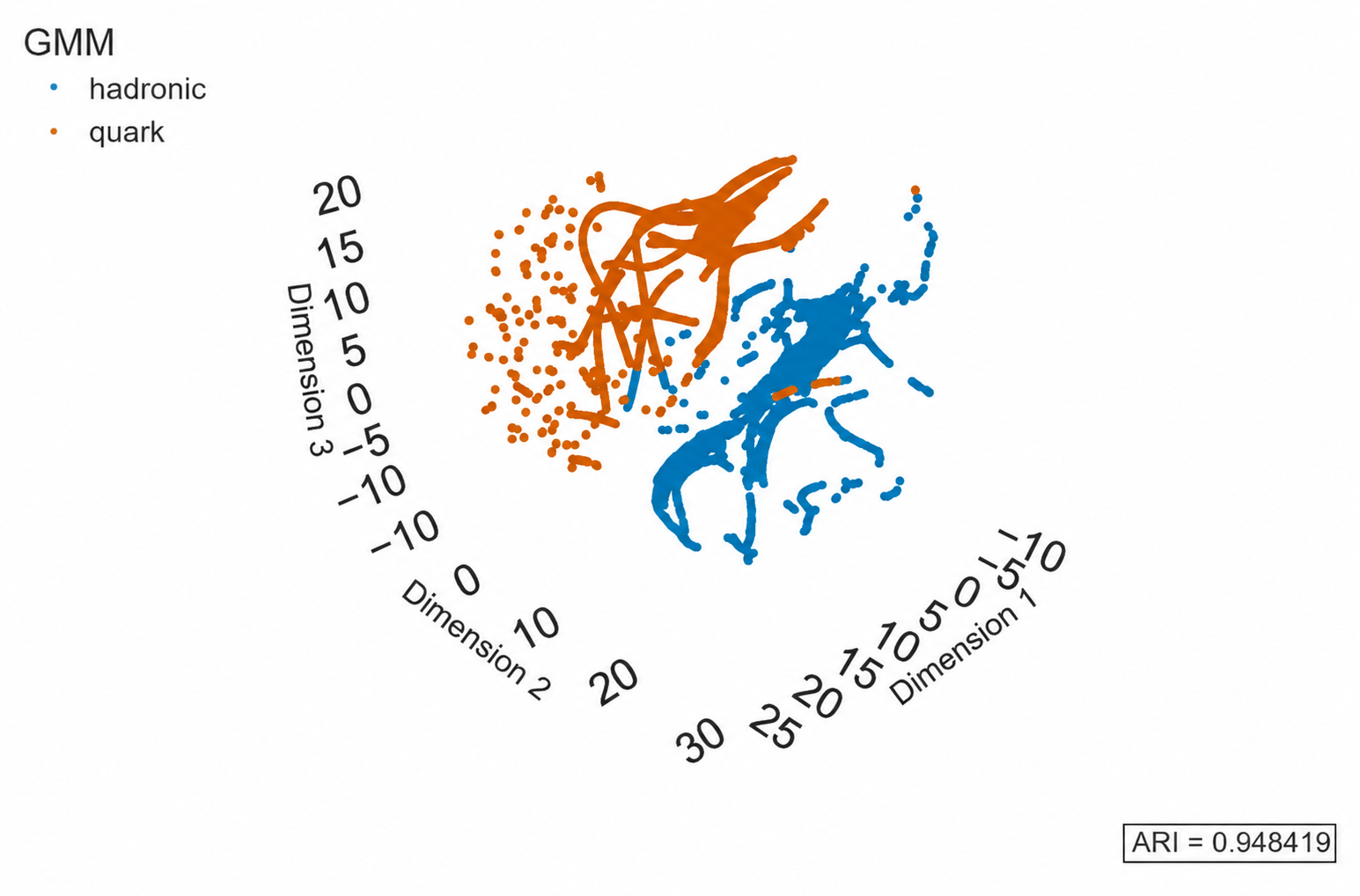}
    \caption{Gaussian Mixture Model (GMM) clustering in the UMAP latent space.}
\end{subfigure}

\caption{Three-dimensional UMAP embedding of the original
five-dimensional stellar-configuration space
$(M,R,\ln\Lambda,k_2,P_c)$.
(a) Reference physical labels distinguishing hadronic
and quark-star configurations.
(b) Clusters obtained by applying a Gaussian Mixture
Model (GMM) to the same embedding.
The two panels exhibit strong agreement between the
recovered clusters and the reference physical categories.
The hyperparameters were selected by maximizing the
mean Adjusted Rand Index (ARI), across ten random seeds.
The resulting clustering performance corresponds to
a mean ARI of $0.9484 \pm 0.0143$, where the uncertainty
denotes the standard deviation across the ten runs.}

\label{fig:umap3d}
\end{figure*}

Fig.~\ref{fig:umap3d} shows the three-dimensional UMAP embedding of the observable parameter space. The left panel displays the true class labels, whereas the right panel shows the clusters obtained by the best, Gaussian Mixture Model (GMM) clustering algorithm with a grid search using the ARI. The  strong visual agreement between the two panels indicates that the embedding captures the intrinsic geometric organization of the data, leading to a clear separation between hadronic and quark-star equations of state. The Isomap embedding shown in Fig.~\ref{fig:isomap3d} exhibits a pronounced separation between the hadronic and quark-star populations, consistent with the high ARI obtained using Agglomerative Clustering.
Similarly, the PaCMAP embedding shown in Fig.~\ref{fig:pacmap3d} exhibits a pronounced separation between the two EoS supercategories, consistent with the high ARI obtained using GMM clustering.

\begin{figure*}[t]
\centering

\begin{subfigure}[t]{0.49\textwidth}
    \centering
    \includegraphics[width=\linewidth]{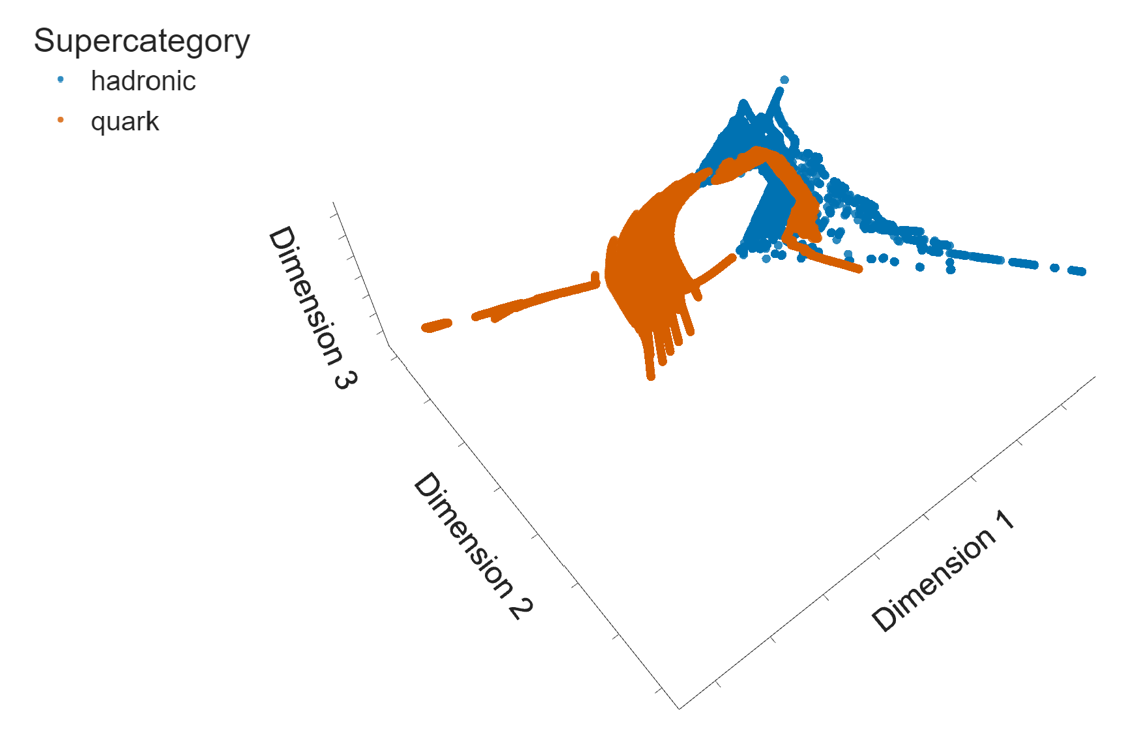}
    \caption{Ground-truth labels.}
\end{subfigure}
\hfill
\begin{subfigure}[t]{0.49\textwidth}
    \centering
    \includegraphics[width=\linewidth]{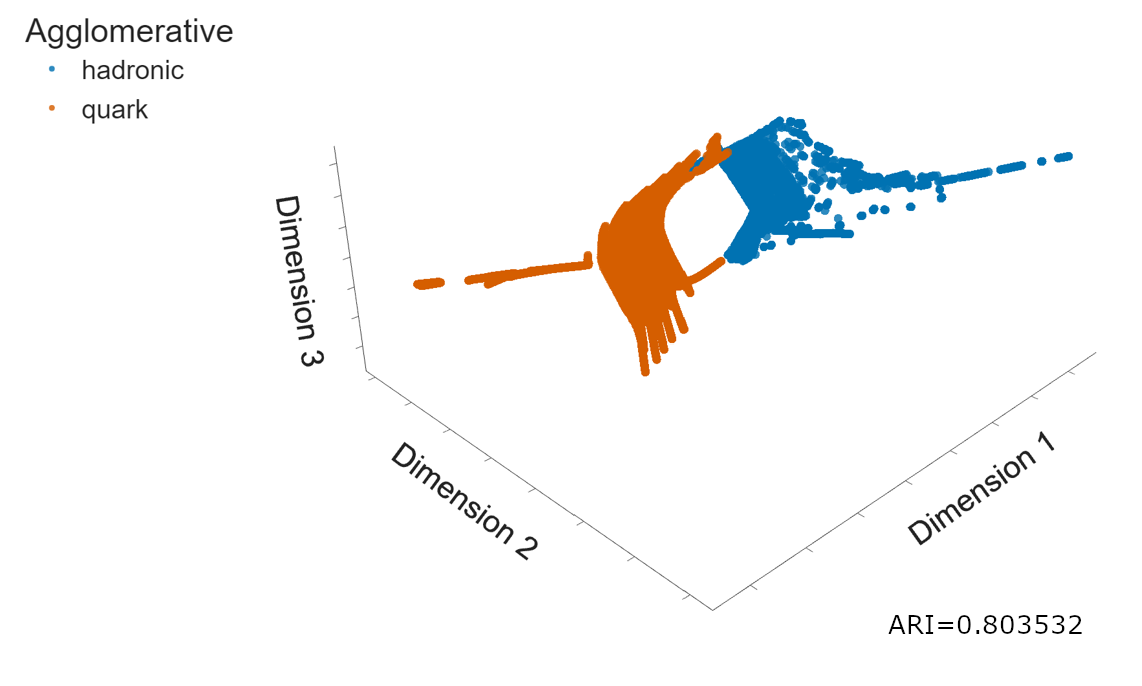}
    \caption{Agglomerative clustering in the Isomap latent space.}
\end{subfigure}

\caption{Three-dimensional Isomap embedding of the
original five-dimensional stellar-configuration space
$(M, R, \ln\Lambda, k_2, P_c)$.
(a) Reference physical labels distinguishing hadronic
and quark-star configurations.
(b) Clusters obtained using Agglomerative Clustering
in the Isomap embedding.
The close agreement between the two panels indicates
that the Isomap embedding captures geometric structure
associated with the two stellar populations.
Although class labels were not used during embedding
construction or clustering, they were employed for
hyperparameter selection through the Adjusted Rand
Index (ARI).
The best clustering performance was achieved in four
dimensions (ARI = 0.813682), whereas the
three-dimensional embedding (ARI = 0.803522) is
presented for visualization purposes.}

\label{fig:isomap3d}
\end{figure*}

\begin{figure*}[t]
\centering

\begin{subfigure}[t]{0.49\textwidth}
    \centering
    \includegraphics[width=\linewidth]{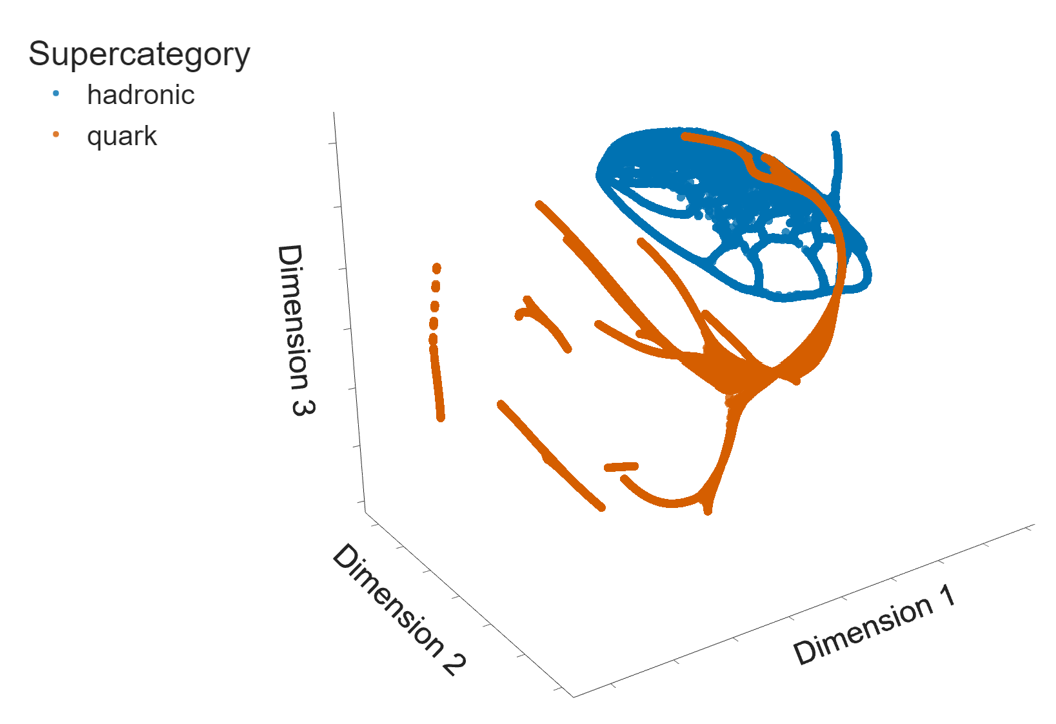}
    \caption{Ground-truth labels.}
\end{subfigure}
\hfill
\begin{subfigure}[t]{0.49\textwidth}
    \centering
    \includegraphics[width=\linewidth]{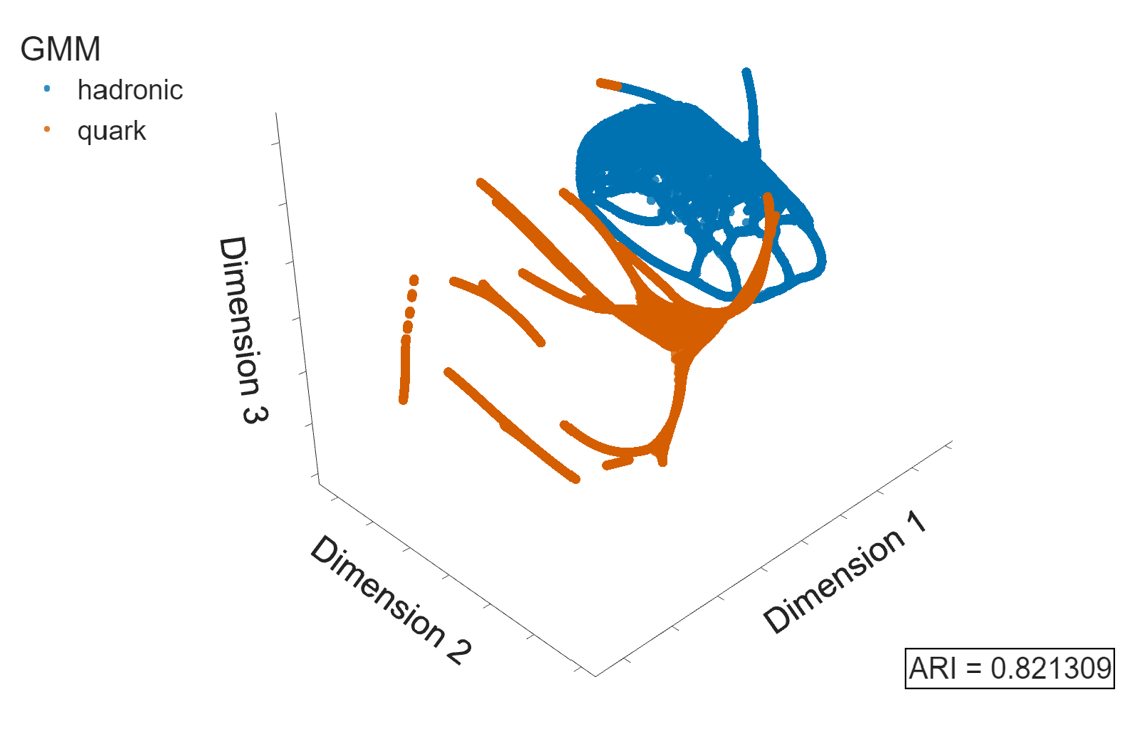}
    \caption{Gaussian Mixture Model (GMM) clustering in the PaCMAP latent space.}
\end{subfigure}

\caption{Three-dimensional PaCMAP embedding of the original
five-dimensional stellar-configuration space
$(M,R,\ln\Lambda,k_2,P_c)$.
(a) Reference physical labels distinguishing hadronic
and quark-star configurations.
(b) Clusters obtained by applying a Gaussian Mixture
Model (GMM) to the same embedding.
The two panels exhibit substantial agreement between
the recovered clusters and the reference physical categories.
The hyperparameters were selected by maximizing the
mean Adjusted Rand Index (ARI) across ten random seeds.
The resulting clustering performance corresponds to
a mean ARI of $0.8213 \pm 0.0124$, where the uncertainty
denotes the standard deviation across the ten runs.}
\label{fig:pacmap3d}
\end{figure*}

\subsection{Stability of the UMAP Embedding}

Since UMAP employs stochastic optimization, its low-dimensional embedding may exhibit a certain degree of variability depending on the random initialization. To assess the robustness of our results, we repeated the complete UMAP + best clustering pipeline using ten different random seeds while keeping all hyperparameters fixed.

Table~\ref{tab:umap_stability} summarizes an example of the statistical performance over the ten independent runs. The resulting embeddings exhibit consistent performance, with a mean Adjusted Rand Index (ARI) of 0.9484 and a standard deviation of only 0.0143. The highest ARI achieved was 0.9641, while the mean clustering accuracy reached 98.69\%. The ARI stayed high for all ten random seeds, so the separation holds for every seed tried (See Appendix Table~\ref{tab:clustering_performance_tot}.)

\begin{table}[ht]
\centering
\caption{Clustering performance stability of the optimized
UMAP--GMM pipeline across ten independent random seeds.
The table reports the mean ARI, standard deviation of
the ARI, maximum ARI, and mean label-matched
clustering accuracy.}
\label{tab:umap_stability}
\begin{tabular}{lc}
\hline
Statistic & Value \\
\hline
Mean ARI & 0.9484 \\
Standard deviation of ARI & 0.0143 \\
Maximum ARI & 0.9641 \\
Mean clustering accuracy & 98.69\% \\
\hline
\end{tabular}
\end{table}

The small dispersion of the ARI values across different random initializations further supports the hypothesis that the observable parameter space possesses a well-defined intrinsic geometric organization, which is consistently recovered by the UMAP embedding.

\begin{figure}[t]
\centering
\includegraphics[width=1\linewidth]{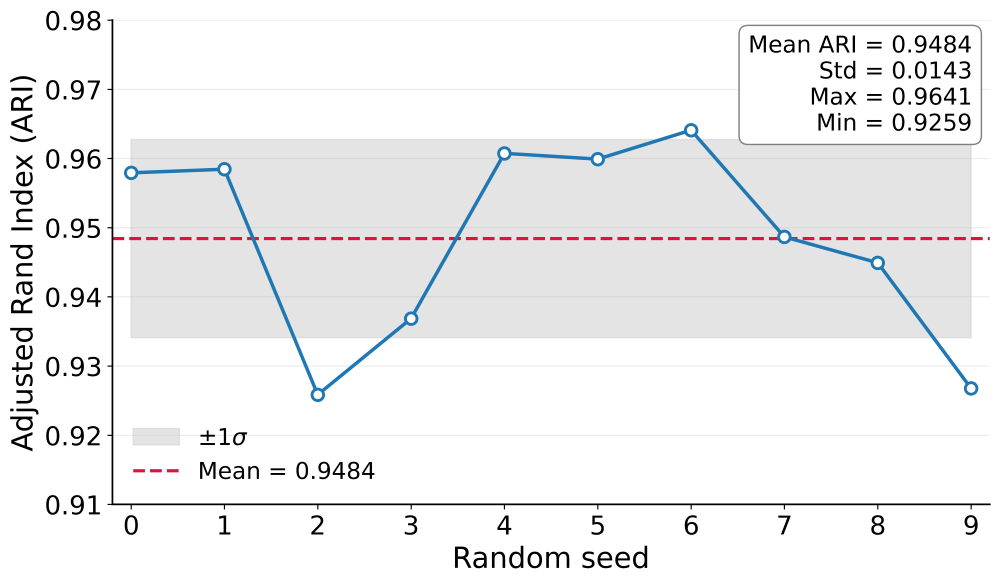}
\caption{Variation of the Adjusted Rand Index (ARI)
across ten runs with different random seeds for the
optimized UMAP--GMM clustering pipeline, with all
hyperparameters held fixed. The blue line shows the
ARI obtained in each run, the dashed red line indicates
the mean ARI (0.9484), and the shaded region represents
one standard deviation (0.0143) around the mean.
The relatively small variability indicates consistent
clustering performance across random initializations.}
\label{fig:umap_robustness}
\end{figure}

%%%%%%%%%%%%%%%%%%%%%%%%%%%%%%%%%%%%%%%%%%%%%%%%%%%%%%%%%%%%%%%%%%%%%%%%%%%%%%
\subsection{Clustering Performance in the Restricted Stellar Mass Range ($1.2$--$2.0\,M_\odot$)}
%%%%%%%%%%%%%%%%%%%%%%%%%%%%%%%%%%%%%%%%%%%%%%%%%%%%%%%%%%%%%%%%%%%%%%%%%%%%%%

To further investigate the ability of unsupervised machine learning
methods,
we performed an additional clustering analysis restricted to the
stellar mass interval $1.2 \leq M/M_\odot \leq 2.0$.
This analysis aims to assess the clustering performance within a
more narrowly defined mass range and to examine whether the
separation between the two stellar populations is preserved
under this selection.

The resulting dataset consists of 8531 stellar configurations,
including 4235 hadronic and 4296 quark-star models.
We considered the same five-dimensional parameter space.
The same clustering algorithms and hyperparameter search strategy
were employed to allow a consistent comparison with the
preceding analysis.

\begin{table}[t]
\centering
\caption{Clustering performance in the original
five-dimensional stellar-configuration space
$(M,R,\ln\Lambda,k_2,P_c)$ for the restricted
stellar mass range $1.2 \leq M/M_\odot \leq 2.0$.
The table reports the highest Adjusted Rand Index
(ARI) obtained for each clustering algorithm across
the evaluated hyperparameter configurations.
For DBSCAN and HDBSCAN, noise points were included
in the ARI calculation.
For K-means, 24 hyperparameter configurations
were evaluated, varying the initialization method
(\texttt{k-means++}, \texttt{random}),
\texttt{n\_init} (10, 20, 50, 100), and
\texttt{max\_iter} (300, 500, 1000).
The highest ARI (0.0316) was obtained with
\texttt{init=random} and \texttt{n\_init=10},
for all three tested values of \texttt{max\_iter}.
}
\label{tab:mass_restricted_original_5d}

\begin{tabular}{lc}
\hline
\textbf{Clustering algorithm} &
\textbf{ARI} \\
\hline
Gaussian Mixture Model (GMM) &
0.1747 \\
HDBSCAN &
0.0814 \\
Agglomerative Clustering &
0.0493 \\
K-means &
0.0316 \\
DBSCAN &
0.0013 \\

\hline
\end{tabular}
\end{table}

%%%%%%%%%%%%%%%%%%%%%%%%%%%%%%%%%%%%%%%%%%%%%%%%%%%%%%%%%%%%%%%%%%%%%%%%%%%%%%
\subsection{Class-Conditional Distributions and Overlap
in the Restricted Mass Range}
\begin{figure*}[t]
\centering
\includegraphics[width=0.82\textwidth]{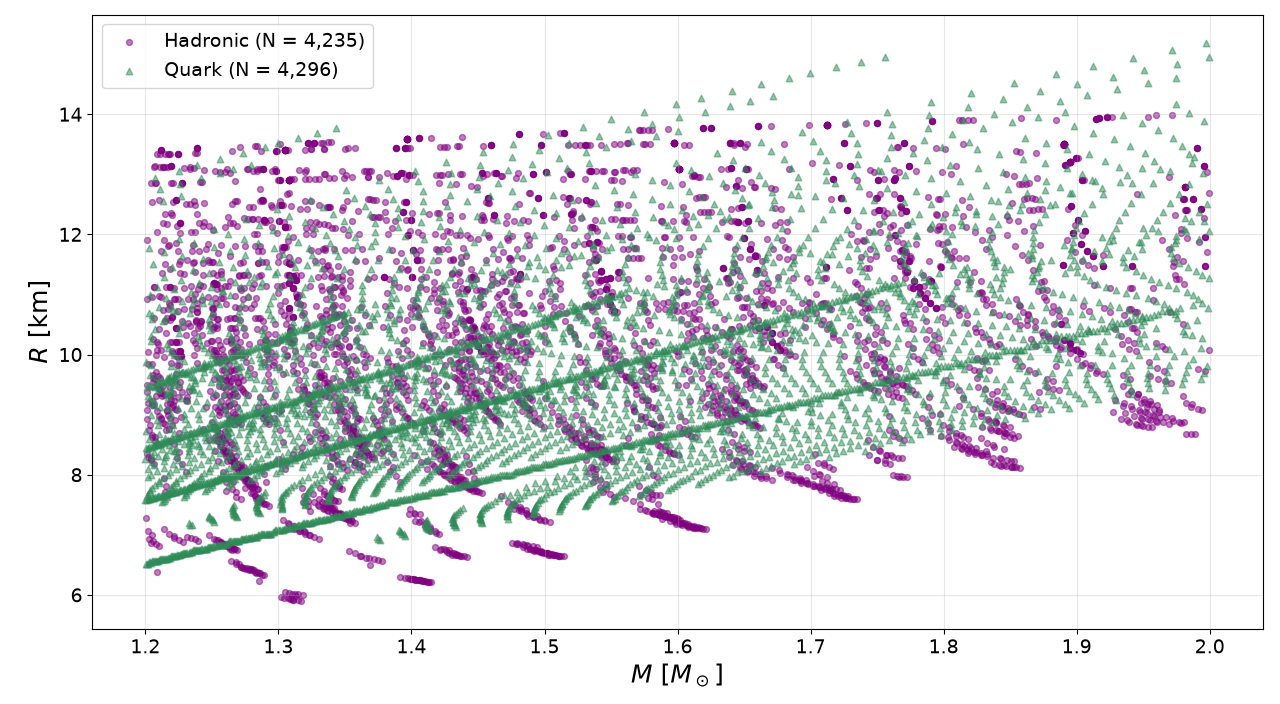}
\caption{Mass--radius diagram of hadronic and quark-star
configurations in the restricted stellar mass range
$1.2 \leq M/M_{\odot} \leq 2.0$.
Purple circles represent hadronic-star configurations
($N = 4235$), whereas green triangles represent
quark-star configurations ($N = 4296$).
The diagram illustrates the distributions and overlap
of the two stellar populations in the mass--radius
parameter space.}
\label{fig:restricted_mass_radius}
\end{figure*}

\begin{figure*}[t]
\centering
\begin{minipage}{0.48\textwidth}
\centering
\includegraphics[width=\linewidth]
{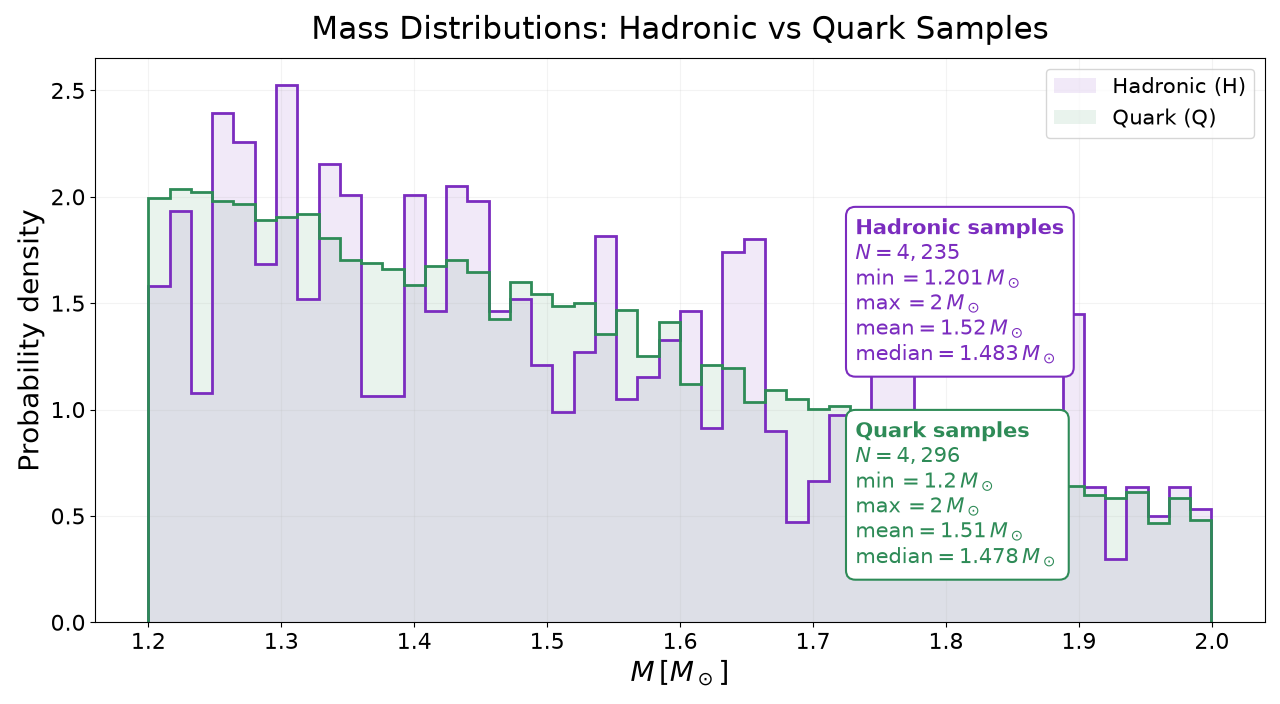}
(a)
\end{minipage}
\hfill
\begin{minipage}{0.48\textwidth}
\centering
\includegraphics[width=\linewidth]
{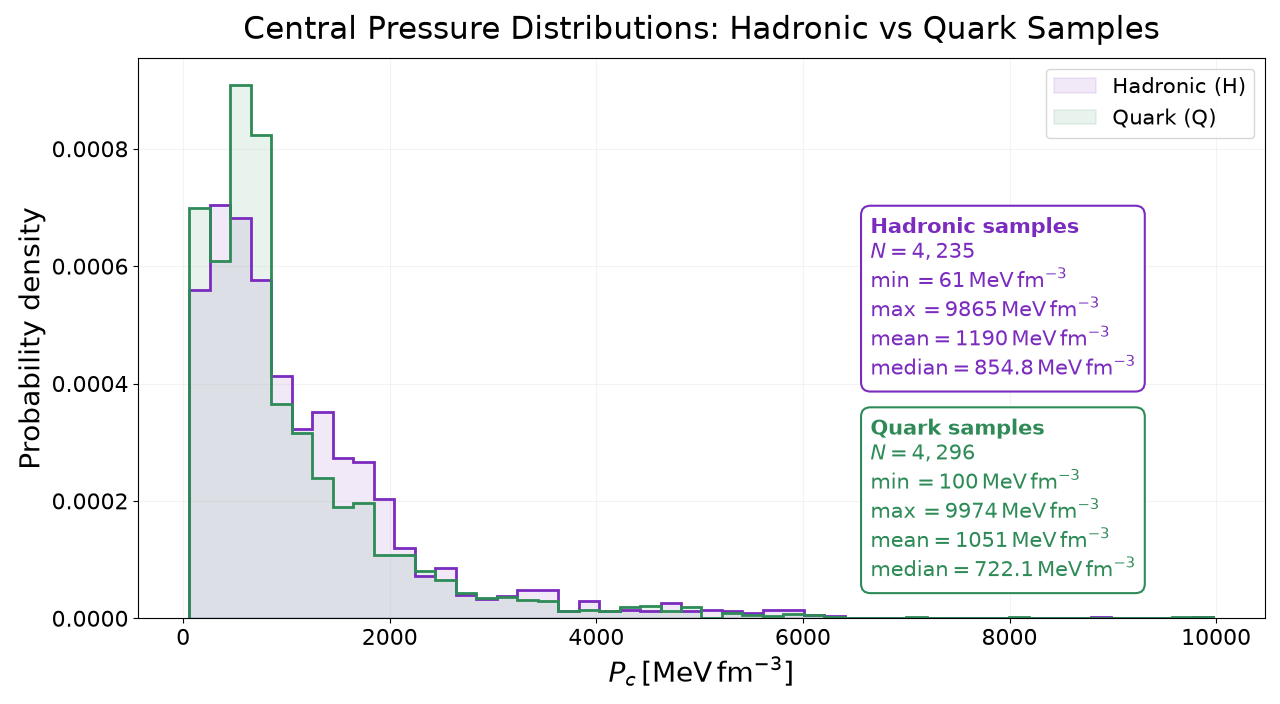}
(b)
\end{minipage}
\caption{Class-conditional probability density distributions
of hadronic and quark-star configurations within the
restricted stellar mass range
$1.2 \leq M/M_{\odot} \leq 2.0$.
Panel (a) presents the stellar mass distributions,
while panel (b) shows the corresponding central-pressure
distributions. Purple and green histograms represent
hadronic- and quark-star configurations, respectively.
The distributions are independently normalized to
facilitate comparison between the two stellar populations.}
\label{fig:restricted_distributions}
\end{figure*}

%%%%%%%%%%%%%%%%%%%%%%%%%%%%%%%%%%%%%%%%%%%%%%%%%%%%%%%%%%%%%%%%%%%%%%%%%%%%%%
To investigate the distribution of hadronic and quark-star
configurations within the restricted stellar mass interval
$1.2 \leq M/M_\odot \leq 2.0$, we examined the corresponding
mass--radius relations and the one-dimensional distributions
of stellar mass and central pressure.
The mass--radius diagram shown in
Fig.~\ref{fig:restricted_mass_radius}
provides a two-dimensional representation of the two
stellar populations, allowing their distributions to be
compared within the selected mass interval.
Of particular interest is the extent to which hadronic
and quark-star configurations occupy common regions
of the mass--radius parameter space.
Such overlap indicates that stellar mass and radius
alone may not be sufficient to uniquely determine
the underlying composition of a compact star.
Similarly, the central-pressure distributions shown
in Fig.~\ref{fig:restricted_distributions}(b)
allow us to investigate whether the two populations
exhibit distinct or overlapping ranges of central
pressure.
The degree of overlap in this parameter is relevant
to understanding whether central pressure alone
can provide sufficient information to distinguish
between hadronic and quark-star configurations.
%%%%%%%%%%%%%%%%%%%%%%%%%%%%%%%%%%%
%%%%%%%%%%%%%%%%%%%%%%%%%%%%%%%%%%
%%%%%%%%%%%%%%%%%%%%%%%%%%%%%%%%%
%%%%%%%%%%%%%%%%%%%%%%%%%%%%%%%%
%%%%%%%%%%%%%%%%%%%%%%%%%%%%%%%
%%%%%%%%%%%%%%%%%%%%%%%%%%%%%%%%%%%%%%%%%%%%%%%%%%%%%%%%%%%%%%%%%%%%%%%%%%%%%%%%%%%%%%%%%%%%%%%%%%%%

\subsection{Results of dimensionality reduction and clustering in the restricted Mass Range}
The results are presented in Table~\ref{tab:mass_restricted_best_performance}.
A similar hierarchy among the dimensionality-reduction methods is
observed, with PaCMAP achieving the highest clustering performance
(ARI = 0.9017), followed by UMAP (ARI = 0.8367) and Isomap
(ARI = 0.7838). In contrast, PCA yields considerably lower
performance (ARI = 0.0991), highlighting the limitations of linear
dimensionality reduction in capturing the underlying structure of
the data.

Compared with the results obtained from the initial clustering
analysis, the improvement in clustering performance is particularly
evident. More importantly, the relative performance of the different
methods remains consistent, with nonlinear dimensionality-reduction
techniques outperforming the linear PCA approach. This observation
provides further support for our initial conclusion that nonlinear
methods are better suited to capturing the complex relationships
underlying the two stellar populations and, consequently, to
separating the two groups in the reduced feature space.
Further details on the dimensionality of the resulting
representations and the corresponding optimal hyperparameter
configurations are provided in
Tables~\ref{tab:mass_restricted_optimal_parameters}--%
\ref{tab:mass_restricted_dimensions} in the Appendix.

\begin{table*}[t]
\centering
\caption{Best clustering performance obtained for
algorithm in the restricted
stellar mass range $1.2 \leq M/M_\odot \leq 2.0$.
The optimal embedding dimension, Adjusted Rand Index
(ARI), and clustering accuracy are reported.
For UMAP and PaCMAP, values represent mean
$\pm$ standard deviation over 10 random seeds.}
\label{tab:mass_restricted_best_performance}

\begin{tabular}{lccc}
\hline
\textbf{Method} &
\textbf{Best dimension} &
\textbf{Best ARI} &
\textbf{Accuracy (\%)} \\
\hline

PCA &
1 &
$0.0991$ &
$65.7484$ \\

UMAP &
4 &
$0.8367 \pm 0.0176$ &
$95.7344 \pm 0.4789$ \\

Isomap &
1 &
$0.7838$ &
$94.2680$ \\

PaCMAP &
4 &
$0.9017 \pm 0.0000$ &
$97.4798 \pm 0.0000$ \\

\hline
\end{tabular}
\end{table*}

\section{Discussion}
\label{sec:discussion}

The results of this study show that the information contained in the five-dimensional feature space $(M,R,\ln\Lambda,k_2,P_c)$ can be represented in lower-dimensional spaces where the two populations are well separated. This separation is much clearer with nonlinear  methods, suggesting that the relationships between compact-star observables cannot be fully captured by simple linear projection.

An important result is the difference between clustering performed directly in the original feature space and clustering applied after nonlinear dimensionality reduction. For the complete dataset, comprising 37528 stellar configurations, direct clustering in the original five-dimensional space achieves a maximum Adjusted Rand Index (ARI) of 0.3596, while the best PCA-based representation yields an ARI of 0.336. In contrast, nonlinear dimensionality reduction leads to a clear improvement. The best-performing representations achieve ARI values of 0.814 for Isomap, 0.821 for PaCMAP, and 0.948 for UMAP. These results show that the information needed to distinguish between the two populations becomes much easier to identify when the nonlinear relationships between the observables are represented in a lower-dimensional space.

The differences between methods are also informative. Isomap builds a representation based on distances along a neighborhood graph, whereas UMAP and PaCMAP use different approaches to preserve local and larger-scale structures. The fact that different clustering algorithms perform best with different embeddings shows that dimensionality reduction and clustering should be treated as complementary parts of the analysis. In our results, Agglomerative Clustering performs best with Isomap, while Gaussian Mixture Models provide the highest ARI for both UMAP and PaCMAP. This suggests that each method produces a different representation of the data and that the choice of clustering algorithm should take this structure into account. In particular, the high ARI obtained with UMAP and GMM shows that a suitable combination of nonlinear representation and clustering can recover the reference stellar categories with a high degree of agreement.

The observed separation is particularly interesting because the two populations overlap in individual observables and in some two-dimensional projections. Their mass distributions overlap within the restricted interval, while the mass--radius and central-pressure distributions do not provide a clear separation in all cases (See Fig.~\ref{fig:restricted_mass_radius}- ~\ref{fig:restricted_distributions}). Nevertheless, the combined feature space contains enough information for nonlinear representations to reveal a much stronger agreement between the resulting clusters and the reference categories. This suggests that the information needed to distinguish the two populations may lie in the relationships between the observables rather than in any single parameter considered separately.

The analysis restricted to $1.2\leq M/M_\odot\leq2.0$ provides an additional test of the method in a mass range of particular astrophysical interest, where hadronic and quark-star configurations show greater overlap. This makes their discrimination more challenging and allows us to test whether unsupervised learning can still distinguish between the two populations under these conditions. The restricted dataset contains 8531 configurations, including 4235 hadronic and 4296 quark-star configurations. While direct clustering in the original five-dimensional space achieves a maximum ARI of 0.175, the best nonlinear representations achieve ARI values of 0.784 for Isomap, 0.837 for UMAP, and 0.902 for PaCMAP. The best-performing method differs from that obtained for the complete dataset, indicating that clustering performance depends on both the sample and the geometry of the embedding.

% The way the dataset was constructed is also important for interpreting the results. Each equation of state is represented by multiple stellar configurations along its mass--radius sequence. This choice is intentional: the aim is to study the distribution of stellar configurations generated by the underlying equations of state, rather than to represent each equation of state by a single point. The dataset therefore includes variations in stellar properties along the sequences and provides the algorithms with information about their combined structure. The clustering results should be interpreted in the context of this representation of the theoretical ensembles. In particular, they describe the sampled configuration space and do not establish that the same separation would be obtained with any sampling strategy or for all possible equations of state.

Another important point is that the observables used in this analysis are physically related rather than statistically independent. The stellar mass, radius, tidal Love number, tidal deformability, and central pressure are all constrained by the underlying equation of state and the stellar-structure equations. The high clustering scores therefore show that the combined set of observables contains information related to the two reference populations, rather than proving that each feature provides independent information. This is consistent with the possibility that nonlinear representations can capture relationships that are not clear from individual observables or linear projections.

The findings provide a basis for comparing the methods and identifying the representations that work best for distinguishing the two populations. The reference labels are used to evaluate the clustering results and select the best-performing configurations, but they are not used to assign cluster membership. The reported maximum ARI values should therefore be understood as the best agreement obtained within the tested hyperparameter space. This approach allows us to assess how well unsupervised clustering can recover the known stellar categories from the structure of the observables.

\section{Conclusions}
\label{sec:conclusion}

In this study, we combined dimensionality reduction with clustering using five stellar properties: mass, radius, tidal deformability, tidal Love number, and central pressure. The results show that nonlinear  methods can provide representations in which the clusters agree closely with the reference stellar categories.

The results demonstrate that nonlinear dimensionality reduction methods (UMAP, PaCMAP, and Isomap) reveal a substantially clearer separation between the two populations than PCA or direct clustering in the original feature space. This separation is largely preserved even within the restricted mass range $1.2\leq M/M_\odot\leq2.0$, although the best-performing embedding method depends on the dataset under consideration. Overall, these findings highlight the importance of nonlinear representations in uncovering the underlying structure of the stellar configuration space.

These findings support the use of unsupervised learning as a tool for studying the structure of compact-star parameter space. 
Future work will focus on extending the analysis to broader sets of equations of state, incorporating additional stellar observables, and testing alternative sampling and hyperparameter-selection strategies. These studies could help establish how robust the observed separation is across different theoretical ensembles and further explore the potential of unsupervised learning for investigating compact-star populations.

%\section{Acknowledgements}
\section*{ACKNOWLEDGMENTS}

Results presented in this work have been produced using the AUTH Compute Infrastructure and Resources.

\section*{Appendix}

\subsection{Initial dataset}

\begingroup
\makeatletter
\setlength{\@fptop}{0pt}
\setlength{\@fpsep}{28pt}
\setlength{\@fpbot}{0pt plus 1fil}
\setlength{\@dblfptop}{0pt}
\setlength{\@dblfpsep}{28pt}
\setlength{\@dblfpbot}{0pt plus 1fil}
\makeatother

\begin{table*}
\caption{Clustering performance obtained in the original
five-dimensional feature space
$(M,R,\ln\Lambda,k_2,P_c)$.
The reported values correspond to the highest
Adjusted Rand Index (ARI) obtained among the
evaluated configurations producing two clusters.
For K-means, 24 hyperparameter configurations were
evaluated, all yielding the same ARI (-0.0007).
The reported parameters represent one of the
tied configurations.
For DBSCAN and HDBSCAN, noise points were
included in the ARI calculation.}
\label{tab:5d_clustering_total}
\begin{ruledtabular}
\begin{tabular}{llc}
\textbf{Clustering algorithm} &
\textbf{Optimal hyperparameters} &
\textbf{ARI} \\
\hline

\multirow{3}{*}{Agglomerative Clustering}
& \texttt{n\_clusters = 2} & \multirow{3}{*}{0.3596} \\
& \texttt{linkage = complete} & \\
& \texttt{metric = cosine} & \\

\hline

\multirow{5}{*}{GMM}
& \texttt{n\_components = 2} & \multirow{5}{*}{0.0808} \\
& \texttt{covariance\_type = spherical} & \\
& \texttt{reg\_covar = 0.001} & \\
& \texttt{init\_params = random} & \\
& \texttt{n\_init = 5} & \\

\hline

\multirow{5}{*}{HDBSCAN}
& \texttt{min\_cluster\_size = 1000} & \multirow{5}{*}{0.0009} \\
& \texttt{min\_samples = None} & \\
& \texttt{metric = manhattan} & \\
& \texttt{cluster\_selection\_epsilon = 0.0} & \\
& \texttt{cluster\_selection\_method = eom} & \\

\hline

\multirow{3}{*}{DBSCAN}
& \texttt{eps = 1.8} & \multirow{3}{*}{0.0001} \\
& \texttt{min\_samples = 30} & \\
& \texttt{metric = manhattan} & \\

\hline

\multirow{4}{*}{K-means}
& \texttt{n\_clusters = 2} & \multirow{4}{*}{-0.0007} \\
& \texttt{init = k-means++} & \\
& \texttt{n\_init = 20} & \\
& \texttt{max\_iter = 300} & \\

\end{tabular}
\end{ruledtabular}
\end{table*}

\begin{table*}[!ht]
\centering
\caption{Best Adjusted Rand Index (ARI) obtained for each manifold learning algorithm in 1D, 2D, 3D, and 4D. For UMAP and PaCMAP, values are reported as mean ± standard deviation over 10 runs using different random seeds.}
\label{tab:ari_dimensions}

\begin{tabular}{llccc}
\hline
\textbf{Method} &
\textbf{1D} &
\textbf{2D} &
\textbf{3D} &
\textbf{4D} \\
\hline

PCA &
$0.3364$ &
$0.2100$ &
$0.0094$ &
$0.0776$ \\

UMAP &
$0.1409 \pm 0.0471$ &
$0.8235 \pm 0.0056$ &
$0.9484 \pm 0.0143$ &
$0.8267 \pm 0.0937$ \\

Isomap &
$0.8035$ &
$0.8035$ &
$0.8035$ &
$0.8137$ \\

PaCMAP &
$0.4141 \pm 0.0055$ &
$0.8161 \pm 0.0025$ &
$0.8213 \pm 0.0124$ &
$0.7936 \pm 0.0024$ \\

\hline
\end{tabular}
\end{table*}

\begin{table*}[!ht]
\centering
\footnotesize
\setlength{\tabcolsep}{2.5pt}

\caption{
Best clustering performance in the original
five-dimensional space and after dimensionality
reduction. UMAP and PaCMAP results are reported
as mean $\pm$ standard deviation over 10 seeds.
Accuracy refers to label-matched clustering accuracy.
}

\label{tab:clustering_performance_tot}

\begin{tabular*}{\textwidth}{
@{}lll@{\extracolsep{\fill}}cc@{}
}
\hline
Representation & Algorithm & Best hyperparameters
& ARI & Accuracy (\%) \\
\hline

Original 5D & Agglomerative &
\parbox[c][2.5cm][c]{6.1cm}{
\raggedright
\shortstack[l]{
\textbf{Dimensionality reduction:}\\
Not applied (original 5D)\\[5pt]
\textbf{Clustering:}\\
n\_clusters=2, linkage=complete\\
metric=cosine
}
} & 0.3596 & 79.9829 \\

\hline

PCA (1D) & Agglomerative &
\parbox[c][2.5cm][c]{6.1cm}{
\raggedright
\shortstack[l]{
\textbf{Dimensionality reduction:}\\
PCA: n\_components=1\\[5pt]
\textbf{Clustering:}\\
n\_clusters=2, linkage=complete\\
metric=cosine
}
} & 0.3364 & 78.9997 \\

\hline

Isomap (4D) & Agglomerative &
\parbox[c][2.35cm][c]{6.1cm}{
\raggedright
\shortstack[l]{
\textbf{Dimensionality reduction:}\\
Isomap: n\_neighbors=50, n\_components=4\\[5pt]
\textbf{Clustering:}\\
n\_clusters=2, linkage=average
}
} & 0.8137 & 95.1023 \\

\hline

PaCMAP (3D) & GMM &
\parbox[c][2.85cm][c]{6.1cm}{
\raggedright
\shortstack[l]{
\textbf{Dimensionality reduction:}\\
PaCMAP: n\_neighbors=50\\
MN\_ratio=1.0, FP\_ratio=2.0\\[5pt]
\textbf{Clustering:}\\
GMM: n\_components=2\\
covariance\_type=full, n\_init=10
}
} & $0.8213 \pm 0.0124$
  & $95.3120 \pm 0.3437$ \\

\hline

UMAP (3D) & GMM &
\parbox[c][2.85cm][c]{6.1cm}{
\raggedright
\shortstack[l]{
\textbf{Dimensionality reduction:}\\
UMAP: n\_neighbors=50, min\_dist=0.05\\
spread=1.5, metric=cosine\\[5pt]
\textbf{Clustering:}\\
GMM: n\_components=2\\
covariance\_type=full, n\_init=10
}
} & $0.9484 \pm 0.0143$
  & $98.6922 \pm 0.3681$ \\

\hline
\end{tabular*}

\end{table*}

\clearpage
\onecolumngrid
\subsection{Restricted Stellar Mass Range dataset $1.2 \leq M/M_\odot \leq 2.0$}

\begin{table*}[!ht]
\centering
\footnotesize
\setlength{\tabcolsep}{4pt}

\caption{
Best-performing hyperparameter configuration
for each algorithm in the restricted
stellar mass range $1.2 \leq M/M_\odot \leq 2.0$,
together with the corresponding embedding dimension,
Adjusted Rand Index (ARI), and clustering accuracy.
For UMAP and PaCMAP, results are reported as
mean $\pm$ standard deviation over 10 random seeds.
(Standard deviations smaller than $0.00005$ are rounded to $0.0000$)}

\label{tab:mass_restricted_optimal_parameters}

\begin{tabular*}{\textwidth}{
@{}l@{\hspace{0.4cm}}l@{\extracolsep{\fill}}ccc@{}
}
\hline

\textbf{Method} &
\textbf{Best hyperparameters} &
\textbf{Dimension} &
\textbf{ARI} &
\textbf{Accuracy (\%)} \\

\hline

PCA &
\parbox[c][2.7cm][c]{6.7cm}{
\raggedright\noindent
\shortstack[l]{
\textbf{Dimensionality reduction:}\\
PCA: $n_{\mathrm{components}}=1$\\[5pt]
\textbf{Clustering (Agglomerative):}\\
$n_{\mathrm{clusters}}=2$, linkage=complete\\
metric=cosine
}
} &
1 &
$0.0991$ &
$65.7484$ \\

\hline

UMAP &
\parbox[c][3.1cm][c]{6.7cm}{
\raggedright\noindent
\shortstack[l]{
\textbf{Dimensionality reduction:}\\
UMAP: $n_{\mathrm{neighbors}}=50$, min\_dist=0.05\\
spread=1.0, metric=cosine\\[5pt]
\textbf{Clustering (K-means):}\\
$n_{\mathrm{clusters}}=2$, init=k-means++\\
n\_init=20
}
} &
4 &
$0.8367 \pm 0.0176$ &
$95.7344 \pm 0.4789$ \\

\hline

PaCMAP &
\parbox[c][3.1cm][c]{6.7cm}{
\raggedright\noindent
\shortstack[l]{
\textbf{Dimensionality reduction:}\\
PaCMAP: $n_{\mathrm{neighbors}}=50$\\
MN\_ratio=0.1, FP\_ratio=5.0\\[5pt]
\textbf{Clustering (GMM):}\\
n\_components=2, covariance\_type=tied\\
n\_init=10
}
} &
4 &
$0.9017 \pm 0.0000$ &
$97.4798 \pm 0.0000$ \\

\hline

Isomap &
\parbox[c][2.7cm][c]{6.7cm}{
\raggedright\noindent
\shortstack[l]{
\textbf{Dimensionality reduction:}\\
Isomap: $n_{\mathrm{neighbors}}=20$\\[5pt]
\textbf{Clustering (GMM):}\\
n\_components=2, covariance\_type=full\\
n\_init=10
}
} &
1 &
$0.7838$ &
$94.2680$ \\

\hline
\end{tabular*}

\end{table*}

\begin{table*}[!ht]
\centering
\caption{Best Adjusted Rand Index (ARI) obtained for
each manifold learning algorithm in one, two, three,
and four dimensions, considering stellar configurations
within $1.2 \leq M/M_\odot \leq 2.0$.
For UMAP and PaCMAP, results are reported as
mean $\pm$ standard deviation over 10 random seeds.
For Isomap, a single value is reported. (Standard deviations smaller than $0.00005$ are rounded to $0.0000$).}
\label{tab:mass_restricted_dimensions}

\begin{tabular}{lcccc}
\hline
\textbf{Method} &
\textbf{1D} &
\textbf{2D} &
\textbf{3D} &
\textbf{4D} \\
\hline

PCA &
$0.0991$ &
$0.0683$ &
$0.0611$ &
$0.0312$ \\

UMAP &
$0.2997 \pm 0.0298$ &
$0.5265 \pm 0.1025$ &
$0.4607 \pm 0.1727$ &
$0.8367 \pm 0.0176$ \\

Isomap &
$0.7838$ &
$0.7200$ &
$0.6225$ &
$0.6078$ \\

PaCMAP &
$0.3644 \pm 0.0098$ &
$0.5004 \pm 0.0000$ &
$0.6336 \pm 0.0000$ &
$0.9017 \pm 0.0000$ \\

\hline
\end{tabular}
\end{table*}

\clearpage
\subsection{Hyperparameter search}
\begin{table*}[!ht]
\centering
\caption{Hyperparameter search space explored for the
dimensionality-reduction methods UMAP, PaCMAP, and
Isomap. The table summarizes the tested hyperparameter
values, embedding dimensions, and number of runs per
configuration. UMAP and PaCMAP were evaluated across
ten different random seeds for each configuration,
whereas Isomap was evaluated once per configuration.}
\label{tab:grid_search}

\begin{tabular}{llccc}
\hline
\textbf{Method} &
\textbf{Parameter} &
\textbf{Values} &
\textbf{Dim.} &
\textbf{Runs} \\
\hline

PCA &
$n_{\rm components}$ &
1, 2, 3, 4 &
1-4 &
1 \\

\hline

UMAP &
$n_{\rm neighbors}$ &
50, 100, 200 &
1-4 &
10 \\

&
$\mathrm{min\_dist}$ &
0.05, 0.20 &
&
\\

&
$\mathrm{spread}$ &
1.0, 1.5 &
&
\\

&
$\mathrm{metric}$ &
Euclidean, cosine &
&
\\
&
$\mathrm{set\_op\_mix\_ratio}$ &
1.0 &
&
\\

&
$\mathrm{init}$ &
pca &
&
\\

&
$n_{\rm epochs}$ &
500 &
&
\\
\hline

PaCMAP &
$n_{\rm neighbors}$ &
50, 100, 200 &
1-4 &
10 \\

&
$\mathrm{MN\_ratio}$ &
0.1, 0.5, 1.0 &
&
\\

&
$\mathrm{FP\_ratio}$ &
1.0, 2.0, 5.0 &
&
\\
\hline

Isomap &
$n_{\rm neighbors}$ &
10, 20, 30, 50, 75, 100 &
1-4 &
1 \\

\hline
\end{tabular}
\end{table*}

\begin{table*}[!ht]
\centering
\footnotesize

\caption{
Clustering hyperparameter search space used with UMAP and PaCMAP embeddings for both the full dataset (37,528 stellar configurations) and the restricted mass-range dataset (8,531 stellar configurations). Parameters with a single reported value were held fixed, whereas parameters with multiple values were varied during the original grid searches.
}

\label{tab:clustering_hyperparameter_search}

\begin{tabular}{lll}
\hline
Clustering algorithm & Hyperparameter & Values \\
\hline

K-means
& \texttt{n\_clusters}
& 2 \\

& \texttt{init}
& \texttt{k-means++} \\

& \texttt{n\_init}
& 20 \\[6pt]

\hline

Agglomerative Clustering
& \texttt{n\_clusters}
& 2 \\

& \texttt{linkage}
& ward, complete, average, single \\

& \texttt{metric}
& Euclidean \\[6pt]

\hline

Gaussian Mixture Model (GMM)
& \texttt{n\_components}
& 2 \\

& \texttt{covariance\_type}
& full, tied, diag, spherical \\

& \texttt{n\_init}
& 10 \\[6pt]

\hline

DBSCAN
& \texttt{eps}
& 0.1, 0.2, 0.3, 0.5, 0.75, 1.0 \\

& \texttt{min\_samples}
& 5, 10, 20, 50 \\

& \texttt{metric}
& Euclidean \\[6pt]

\hline

HDBSCAN
& \texttt{min\_cluster\_size}
& 20, 50, 100, 200 \\

& \texttt{min\_samples}
& None, 5, 10, 20 \\

& \texttt{metric}
& Euclidean \\

\hline
\end{tabular}

\end{table*}

\clearpage
%%%%%%%%%%%%%%%%%%%%%%%%%%%%%%%%%%%%%%%
%%%%%%%%%%%%%%%%%%%%%%%%%%%%%%%%%%%%%%%%

\end{document}